\documentclass[12pt]{article}

\usepackage{amssymb}

\usepackage{amsmath}
\usepackage{amsthm}
\usepackage{graphicx,psfrag,epsf}
\usepackage{enumerate}
\usepackage{natbib}
\usepackage{url}
\usepackage{booktabs}
\usepackage{siunitx}
\usepackage{array}
\usepackage{multirow}

\usepackage{adjustbox}
\usepackage{rotating}
\usepackage{lscape}
\usepackage{xcolor}
\usepackage[hidelinks]{hyperref}
\usepackage{float}

\newtheorem{theorem}{Theorem}

\newtheorem{lemma}{Lemma}
\newtheorem{proposition}{Proposition}
\newtheorem{assumption}{Assumption}

\date{December 22, 2026}
\begin{document}

\def\spacingset#1{\renewcommand{\baselinestretch}{#1}\small\normalsize} \spacingset{1}

{
  \title{\bf Regression Discontinuity in Time}
  \author{
    \hspace{2cm} \\
    Haojiao Zhao\thanks{Email: \texttt{zhaohaojiao@stu.pku.edu.cn}.} \\
    Department of Business Statistics and Econometrics \\
    Guanghua School of Management, Peking University \\
    \and
    Xiaojun Song\thanks{Corresponding author. Email: \texttt{sxj@gsm.pku.edu.cn}. This work was supported by the National Natural Science Foundation of China [Grant Numbers 72373007, 72333001, and 72621002]. The author also gratefully acknowledges the research support from the Center for Statistical Science of Peking University and the Key Laboratory of Mathematical Economics and Quantitative Finance (Peking University) of the Ministry of Education, China.} \\
    Department of Business Statistics and Econometrics \\
    Guanghua School of Management, Peking University
  }
  \maketitle
}

\bigskip
\begin{abstract}
We study regression discontinuity in time (RDiT) when a policy begins at a known date and every observed unit is treated thereafter. Under no anticipation and continuity of the unconditional potential outcome means, the jump in the observed mean identifies the average treatment effect at the cutoff. We derive the joint limiting distribution of local linear estimators of the outcome and covariate jumps under local stationarity and weak dependence. Relative to no adjustment, pooled weighted least squares (WLS) can reduce the average single-period variance of the two adjusted outcomes yet increase the asymptotic variance of the estimated jump. Among linear adjustments with a common coefficient on both sides, the optimal adjustment minimizes the average long-run variance of these outcomes. When the shock and covariate sequences are independent, both methods approximate the average of the treated and untreated conditional means at the cutoff. We estimate the optimal coefficient and the jump on the same sample and construct confidence intervals using long-run covariance estimates and robust bias correction.
\end{abstract}

\noindent{\it Keywords:} Regression discontinuity in time; covariate adjustment; long-run variance; local stationarity; robust bias correction.

\newpage
\spacingset{1.45}

\section{Introduction}

To estimate the immediate treatment effect of a policy, we need to infer what the mean outcome would have been without the policy at the time of implementation. In studies with multiple units, a randomized rollout can provide a comparison group by design. Difference-in-differences and event studies often exploit differences in adoption times across units to estimate counterfactual changes in outcomes \citep{CallawaySantAnna2021}.

We study settings in which a policy starts at a known date and every observed unit is treated thereafter. The policy may cover all units at once, or researchers may lack comparable data on untreated units. When more than one treated unit is observed, the analysis uses the resulting time series of outcomes, such as a cross-sectional average. Regression discontinuity in time (RDiT) compares outcomes on either side of the cutoff, applying the logic of sharp regression discontinuity (RD) with time as the running variable. Applications include studies of the effects of driving restrictions and gasoline regulations on air quality \citep{Davis2008,Auffhammer2011} and public transit disruptions on traffic congestion \citep{Anderson2014}. If there is no anticipation and the unconditional potential outcome means $m_0$ and $m_1$ are continuous at the cutoff, the jump in the observed mean identifies the average treatment effect there.

We estimate the jump using local linear regressions on either side of the cutoff. Within the local window, observations may be strongly correlated. We study the information in the local window using an infill framework under local stationarity \citep{Dahlhaus1997,Vogt2012} and nonparametric trend estimation under serial dependence \citep{Wu2007}. The functions $m_0$ and $m_1$ evolve in rescaled time $u=t/T\in(0,1]$, while dependence decays with the number of periods between observations. A shrinking window of bandwidth $h$ contains on the order of $Th$ observations.

We ask what is the gain of a linear covariate adjustment in RDiT. In conventional RD with independent observations, pooled weighted least squares (WLS) can be asymptotically optimal among common linear adjustments \citep{Calonico2019,Noack2026}. In RDiT, the probability limit of the pooled WLS coefficient minimizes the average single-period variance of the two adjusted outcomes. The asymptotic variance of the estimated jump also depends on their autocovariances at nonzero lags. Even with a single covariate, the two criteria can yield coefficients of opposite signs, and the pooled WLS estimator can be less precise than the unadjusted estimator. We derive the optimal coefficient for a common linear adjustment and quantify the efficiency gains over pooled WLS and no adjustment.

We allow serial dependence within the shock and covariate sequences and assume independence between the two sequences. Under this assumption, pooled WLS and the optimal linear adjustment approximate the same function, the average of the treated and untreated conditional means at the cutoff. They differ in whether they minimize the single-period variance or the long-run variance of the approximation error.
We estimate the adjustment coefficient and the standard error of the adjusted estimator from the heteroskedasticity and autocorrelation consistent (HAC) covariance matrices. The consistency of kernel HAC estimator is provided based on local linear regression residuals.

The rest of the paper is organized as follows. Section~\ref{sec:framework} covers identification and estimation of the average treatment effect at the cutoff. Section~\ref{sec:asymptotics} derives the asymptotic distribution used to compare adjustments in Section~\ref{sec:efficiency} and construct confidence intervals in Section~\ref{sec:inference}. Section~\ref{sec:conclusion} concludes. Proofs of the theoretical results are provided in the Appendix.

\section{Framework}\label{sec:framework}
\subsection{Potential outcomes and local stationarity}
Let $Y_{t,T}(d)$ denote the potential outcome at time $t$ under treatment state $d\in\{0,1\}$. Treatment begins at $t_0$, so $D_t=\mathbf{1}(t\ge t_0)$. For $t\ge t_0$, we observe $Y_{t,T}=Y_{t,T}(1)$. Write $u_t=t/T$. We assume that the known cutoff $u_0=t_0/T\in(0,1)$ remains fixed as $T\to\infty$.\footnote{To simplify notation, we state the results for a sequence of sample sizes $T$ with $t_0=u_0T$ an integer. For general $u_0$, take $t_0=\lceil u_0T\rceil$, so that $t_0/T=u_0+O(T^{-1})$. In this case, the average treatment effect at the cutoff is defined as the limit of the average treatment effect at $t_0$ as $T\to\infty$.}

The two potential outcomes follow the location-scale model
\[
 Y_{t,T}(d)=m(d,u_t,X_{t,T})+\sigma_Y(d,u_t,X_{t,T})\varepsilon_t,
 \qquad d=0,1,
\]
where $X_{t,T}\in\mathbb R^p$ is a vector of covariates of fixed dimension $p$. The functions $m(d,u,x)$ and $\sigma_Y(d,u,x)$ specify the location and scale, respectively. The two potential outcomes share the same shock $\varepsilon_t$, but treatment can change the response to that shock through $\sigma_Y(d,u,x)$.
Write
\[
 X_{t,T}=X_t(u_t),\qquad g(u)=\mathbb E[X_t(u)].
\]
Let $\mathcal U\subset[0,1]$ be a fixed neighborhood of $u_0$. We assume that $\mathbb E[\varepsilon_t]=0$ and that the shock sequence $\{\varepsilon_t\}_{t\in\mathbb Z}$ and the associated covariate processes $\{X_t(u)\}_{t\in\mathbb Z}$ are jointly strictly stationary in $t$ for every finite collection of rescaled times $u\in\mathcal U$. Holding $u$ fixed gives the stationary potential outcomes
\[
 Y_t(d,u)=m\bigl(d,u,X_t(u)\bigr)+\sigma_Y\bigl(d,u,X_t(u)\bigr)\varepsilon_t.
\]
Then $Y_{t,T}(d)=Y_t(d,u_t)$. Define the unconditional potential outcome means by $m_d(u)=\mathbb E[Y_t(d,u)]$ for $d=0,1$. When the scale depends on the covariates, $\mathbb E[\varepsilon_t]=0$ alone does not imply that the product $\sigma_Y(d,u,X_t(u))\varepsilon_t$ has mean zero. Our target is the average treatment effect at the cutoff
\[
 \tau=\mathbb E[Y_{t_0,T}(1)-Y_{t_0,T}(0)]=m_1(u_0)-m_0(u_0).
\]

\begin{assumption}[Local stationarity]
Let $H_t(d,u)=\bigl(Y_t(d,u),X_t(u)'\bigr)'$.\label{Assumption_continuity} There exist $\rho>0$ and $C<\infty$ such that for all $u,v\in\mathcal U$ and $d\in\{0,1\}$,
\[
 \mathbb E\bigl\|H_t(d,u)-H_t(d,v)\bigr\|^\rho \le C|u-v|^\rho.
\]
For each $d$, the family $\{\|H_t(d,u)\|:u\in\mathcal U\}$ is uniformly integrable.
\end{assumption}

\begin{assumption}[No Anticipation] \label{Assumption_anticipation}
    $Y_{t,T}=Y_{t,T}(0)\,\, a.s.$ for $t<t_0$.
\end{assumption}

\begin{assumption}[Covariate] \label{Assumption_covariate}
    Treatment does not affect the covariate process $\{X_t(u):t\in\mathbb Z,\,u\in\mathcal U\}$.
\end{assumption}

Adjusting for a covariate affected by treatment could remove part of the effect transmitted through it. Under Assumptions~\ref{Assumption_continuity} and~\ref{Assumption_covariate}, the covariate mean $g$ is continuous at $u_0$ and common to both treatment states.

\subsection{Identification at the cutoff}\label{sec:ident}
Under Assumptions~\ref{Assumption_continuity} and~\ref{Assumption_anticipation}, the jump in the observed mean identifies the average treatment effect at the cutoff,
\[
 \tau=\lim_{u\downarrow u_0}m_1(u)-\lim_{u\uparrow u_0}m_0(u).
\]
By no anticipation, we observe untreated outcomes before $t_0$. By continuity, the left limit recovers $m_0(u_0)$ and the right limit recovers $m_1(u_0)$. If Assumption~\ref{Assumption_anticipation} fails, the observed outcome before $t_0$ may differ from $Y_{t,T}(0)$. An unrelated jump in $m_0$ at $u_0$ would invalidate this comparison. Appendix~\ref{app:local} proves continuity and gives sufficient conditions for Assumption~\ref{Assumption_continuity}.

In conventional sharp RD, let $R$ denote the running variable and $Y(d)$ the potential outcome under treatment state $d$. If $r\mapsto\mathbb E[Y(d)\mid R=r]$ is continuous at the cutoff for $d=0,1$, comparing units just above and below it identifies the average treatment effect there \citep{ImbensLemieux2008}. Here we compare observations from a single time series on a grid that becomes dense around $u_0$. On a fixed finite grid, continuity alone does not identify $m_0(u_0)$.

In our setting, no untreated comparison group is available after the intervention. This precludes conventional difference-in-differences and event-study designs that rely on untreated or not-yet-treated units \citep{CallawaySantAnna2021}. In practice, when unit-level outcomes are available and exposure intensity varies across treated units, continuous-treatment difference-in-differences can be used alongside RDiT. The RDiT model considered here uses a single outcome series and requires no such cross-sectional variation.

A time-series experiment can randomize the current treatment conditional on past assignments \citep{Bojinov2019}. Here the treatment path is fixed, and $\tau$ averages over the joint distribution of $X_{t_0}(u_0)$ and $\varepsilon_{t_0}$. Identification of $\tau$ does not require independence between the shocks and the covariates. The realized effect at $t_0$ includes both the difference between the two location functions and the term
\[
 \bigl[\sigma_Y(1,u_0,X_{t_0}(u_0))-\sigma_Y(0,u_0,X_{t_0}(u_0))\bigr]\varepsilon_{t_0}.
\]
When the scales differ, the realized effect can depend on the particular shock at $t_0$. The mean jump alone generally cannot identify this realization.

\subsection{Estimation}\label{sec:estimation}

We estimate the jump in the outcome mean and the jump in each covariate mean. Even with continuous covariate means, the fitted intercepts on the two sides can differ by chance. This imbalance can help predict the estimation error in the outcome jump.

Let $h>0$ be the bandwidth and $K$ the kernel. Write $z_t=(u_t-u_0)/h$ and $K_h(x)=K(x/h)/h$. The left side ($s=-$) contains observations with $t<t_0$ and the right side ($s=+$) those with $t\ge t_0$. On each side, fit separate local linear regressions for the outcome and each covariate,
\[
 \begin{aligned}
 (\hat a_{Y,s},\hat b_{Y,s})
 &=\arg\min_{a,b\in\mathbb R}
   \sum_{t\text{ on side }s} K_h(u_t-u_0)(Y_{t,T}-a-bz_t)^2,\\
 (\hat a_{X,s},\hat b_{X,s})
 &=\arg\min_{a,b\in\mathbb R^p}
   \sum_{t\text{ on side }s} K_h(u_t-u_0)\|X_{t,T}-a-bz_t\|^2 .
 \end{aligned}
\]
The second expression collects the $p$ separate covariate regressions. The differences between the fitted intercepts give the estimated jumps
\[
 \hat\tau_Y=\hat a_{Y,+}-\hat a_{Y,-},\qquad
 \hat\tau_X=\hat a_{X,+}-\hat a_{X,-}.
\]
Since all fits use the same time grid, kernel and bandwidth, the two jumps have the same weights,
\[
 \hat\tau_Y=\sum_{t=1}^T\ell_{t,T}Y_{t,T},\qquad
 \hat\tau_X=\sum_{t=1}^T\ell_{t,T}X_{t,T}.
\]
Here $\ell_{t,T}$ is the weight on observation $t$ in the right intercept or the negative of its weight in the left intercept. Appendix~\ref{app:weights} derives these weights.

For a common adjustment coefficient $\gamma\in\mathbb R^p$, define the adjusted estimator
\begin{equation}\label{eq:jump}
 \hat\tau(\gamma)=\hat\tau_Y-\hat\tau_X'\gamma .
\end{equation}
By linearity, this is the local linear jump in $Y_{t,T}-X_{t,T}'\gamma$. The choice $\gamma=0$ gives the unadjusted estimator. Since $g$ is continuous at the cutoff, the adjustment subtracts $g(u_0)'\gamma$ from both $m_0(u_0)$ and $m_1(u_0)$, leaving their difference $\tau$ unchanged.

\section{Asymptotic Properties}\label{sec:asymptotics}
\subsection{Assumptions}
\begin{assumption}[Sequence independence]\label{Assumption_exogeneity}
The sequence $\{\varepsilon_t\}_{t\in\mathbb Z}$ is independent of the covariate process $\{X_t(u):t\in\mathbb Z,\,u\in\mathcal U\}$.
\end{assumption}

Both the shocks and the covariates can be serially dependent. Let $\mathcal G_X=\sigma(X_s(u):s\in\mathbb Z,\,u\in\mathcal U)$. Since $\mathbb E[\varepsilon_t]=0$, Assumption~\ref{Assumption_exogeneity} gives
\[
 \mathbb E[Y_t(d,u)\mid\mathcal G_X]=m(d,u,X_t(u)),\qquad u\in\mathcal U.
\]
By iterated expectations, the location function $m(d,u,X_t(u))$ is also the conditional mean of $Y_t(d,u)$ given $X_t(u)$. Averaging over the covariates gives $m_d(u)=\mathbb E[m(d,u,X_t(u))]$. The scale $\sigma_Y(d,u,X_t(u))$ allows the conditional variance to depend on the covariates. The contribution of the shock $\varepsilon_{t_0}$ to the realized effect in Section~\ref{sec:ident} has conditional mean zero even when the two scales differ.

To measure dependence over time, let
\[
 \mathcal F^\varepsilon_{a:b}=\sigma(\varepsilon_s:a\le s\le b),\qquad
 \mathcal F^X_{a:b}=\sigma(X_s(u):a\le s\le b,\,u\in\mathcal U).
\]
For $j\in\{\varepsilon,X\}$, define
\[
 \alpha_j(k)=\sup_{t\in\mathbb Z}
 \sup_{\substack{A\in\mathcal F^j_{-\infty:t}, B\in\mathcal F^j_{t+k:\infty}}}
 \bigl|\mathbb P(A\cap B)-\mathbb P(A)\mathbb P(B)\bigr|.
\]
Each coefficient measures dependence between events up to period $t$ and events from period $t+k$ onward. For the covariates, each event can involve the entire family of rescaled times $u\in\mathcal U$.

\begin{assumption}[Mixing and moments]
The shock sequence\label{Assumption_mixing} and the family of associated covariate processes are each $\alpha$-mixing in $t$. For some $\delta>0$ and for both $d=0,1$,
\[
 \begin{gathered}
 \sum_{k=1}^\infty\left[
 \alpha_\varepsilon(k)^{\delta/(2+\delta)}
 +\alpha_X(k)^{\delta/(2+\delta)}\right]<\infty,\qquad
 \mathbb E|\varepsilon_t|^{2+\delta}<\infty,\\
 \sup_{\substack{u\in\mathcal U}}\mathbb E|Y_t(d,u)|^{2+\delta}<\infty,
 \qquad \sup_{u\in\mathcal U}\mathbb E\|X_t(u)\|^{2+\delta}<\infty .
 \end{gathered}
\]
\end{assumption}

Let $\mathcal F_{a:b}=\mathcal F^\varepsilon_{a:b}\vee\mathcal F^X_{a:b}$ denote the information generated by both processes over the same periods. Write $\alpha(k)$ for the mixing coefficient defined above using $\mathcal F_{a:b}$. By sequence independence and Lemma~\ref{lem:mixing} in Appendix~\ref{app:mixing}, the joint coefficients satisfy $\sum_{k\ge1}\alpha(k)^{\delta/(2+\delta)}<\infty$. In particular, $\alpha(k)$ bounds the dependence between events determined by $(\varepsilon_t,X_t(u_t))$ and by $(\varepsilon_{t+k},X_{t+k}(u_{t+k}))$ whenever both rescaled times lie in $\mathcal U$.

\begin{assumption}[Smoothness] \label{Assumption_smooth}
The functions $m_0$, $m_1$ and $g$ are twice continuously differentiable on a neighborhood of $u_0$, with Lipschitz continuous second derivatives. Hence each of them equals its second-order Taylor polynomial at $u_0$ plus a remainder bounded by $C|u-u_0|^3$.
\end{assumption}

\begin{assumption}[Kernel]\label{Assumption_kernel}
The kernel $K$ is bounded, nonnegative, symmetric, compactly supported on $[-1,1]$ and piecewise Lipschitz with finitely many pieces. It has positive integral. The support restriction is without loss of generality: any compactly supported kernel can be rescaled to have support in $[-1,1]$.
\end{assumption}

\begin{assumption}[Bandwidth] \label{Assumption_bandwdith}
    $T\to\infty$, $h\to0$, $Th\to\infty$, with deterministic bandwidth $h$.
\end{assumption}

\subsection{Leading bias and long-run covariances}
For fixed $\gamma$, the adjusted mean $m_d(u)-g(u)'\gamma$ has second derivative $m_d''(u_0)-g''(u_0)'\gamma$ at the cutoff. Under Assumptions~\ref{Assumption_continuity}--\ref{Assumption_bandwdith}, kernel symmetry and a common bandwidth imply that the covariate term cancels from the order-$h^2$ bias of the jump. All fixed common linear adjustments therefore share the same leading bias
\begin{equation}\label{bias}
 B_Y=\frac{h^2}{2}\,\mathcal B_K\bigl[m_1''(u_0)-m_0''(u_0)\bigr]=:h^2\beta_\tau .
\end{equation}
$\mathcal B_K$ and $\mathcal V_K$ are the kernel constants derived in Appendix~\ref{app:weights}.
The variance of a weighted sum of observations depends on covariances across periods. For jointly stationary processes with absolutely summable cross-covariances, write
\[
 \operatorname{LRV}[A,B]=\sum_{k=-\infty}^{\infty}\operatorname{Cov}[A_t,B_{t+k}],
 \qquad \operatorname{LRV}[A]=\operatorname{LRV}[A,A].
\]
For $s\in\{-,+\}$, let $d_-=0$ and $d_+=1$. The long-run covariance matrix of the outcome and covariates at the cutoff on side $s$ is
\[
 \Omega_s=\operatorname{LRV}[H_t(d_s,u_0)] = \begin{pmatrix} \Omega_{YY,s} & \Omega_{XY,s}' \\ \Omega_{XY,s} & \Omega_{XX} \end{pmatrix}.
\]
The covariate block is common to both sides and their average is given by
\[
 \bar\Omega_{XY}=\tfrac12(\Omega_{XY,-}+\Omega_{XY,+}),\qquad
 \bar\Omega_{YY}=\tfrac12(\Omega_{YY,-}+\Omega_{YY,+}).
\]

\subsection{Asymptotic distribution}
\begin{theorem}\label{thm:general}
Suppose Assumptions~\ref{Assumption_continuity}--\ref{Assumption_bandwdith} hold.
\begin{enumerate}[(i)]
\item For any $\hat\gamma=O_p(1)$,
\[
 \hat\tau(\hat\gamma)-\tau=O_p\bigl(h^2+(Th)^{-1/2}\bigr)=o_p(1).
\]
\item If $Th^7\to0$, the two estimated jumps satisfy
\[
 \sqrt{Th}\begin{pmatrix}\hat\tau_Y-\tau-B_Y\\ \hat\tau_X\end{pmatrix}
 \xrightarrow{d} N\!\left(0,\,\mathcal V_K\begin{pmatrix}
 \bar\Omega_{YY}&\bar\Omega_{XY}'\\
 \bar\Omega_{XY}&\Omega_{XX}
 \end{pmatrix}\right).
\]
\item If $Th^7\to0$ and $\hat\gamma\xrightarrow{p}\gamma$ for a fixed $\gamma\in\mathbb R^p$, then
\begin{equation}\label{eq:general}
 \sqrt{Th}\bigl[\hat\tau(\hat\gamma)-\tau-B_Y\bigr]\xrightarrow{d}N\bigl(0,V_\tau(\gamma)\bigr),
\end{equation}
where the variance is given by
\begin{equation}\label{eq:time}
\begin{aligned}
 V_\tau(\gamma)&=\mathcal V_K\bigl(\bar\Omega_{YY}-2\gamma'\bar\Omega_{XY}+\gamma'\Omega_{XX}\gamma\bigr)\\
 &=\frac{\mathcal V_K}{2}\Bigl(\operatorname{LRV}\bigl[Y_t(0,u_0)-X_t(u_0)'\gamma\bigr] + \operatorname{LRV}\bigl[Y_t(1,u_0)-X_t(u_0)'\gamma\bigr]\Bigr).
\end{aligned}
\end{equation}
\end{enumerate}
\end{theorem}

Part (ii) gives $\sqrt{Th}\,\hat\tau_X=O_p(1)$ even when the limiting covariance matrix is singular. Thus estimating $\gamma$ consistently on the same observations as the jumps has no first-order effect on the distribution in part (iii). If $Th^5\to0$, the bias term is asymptotically negligible and the limits in (ii) and (iii) hold without subtracting $B_Y$. 

Equation~\eqref{eq:time} shows how serial dependence affects precision. Positive autocovariances raise the long-run variance of each adjusted outcome, while negative autocovariances offset part of its single-period variance. The fitted intercepts can be correlated in finite samples. At a fixed lag $k>0$, the window contains on the order of $Th$ pairs on each side but at most $k$ pairs across the cutoff. The latter contribute $O(k/(Th))$ to the scaled variance. The mixing and moment conditions give a summable bound on the cross-cutoff covariances that is uniform in $T$ (Appendix~\ref{app:mixing}). Thus only the two within-side long-run variances enter the limit, with equal weights $\mathcal V_K/2$ by symmetry.

\section{Efficiency of Covariate Adjustment}\label{sec:efficiency}
Under Assumptions~\ref{Assumption_continuity}--\ref{Assumption_bandwdith}, all fixed common linear adjustments share the order-$h^2$ bias term in \eqref{bias} for a given kernel and bandwidth. When $Th^7\to0$, Theorem~\ref{thm:general}(iii) shows that replacing a fixed coefficient by a consistent estimator leaves the limiting distribution unchanged. We therefore compare adjustments through $V_\tau(\gamma)$ evaluated at their population coefficients.

\subsection{Variance decomposition for a common linear adjustment}\label{sec:sources}
To see which part of the variance in \eqref{eq:time} a common linear adjustment can reduce, define
\begin{equation}\label{eq:identified}
 a_*(x)=\tfrac12\bigl[m(1,u_0,x)+m(0,u_0,x)\bigr],\qquad
 r_\gamma(x)=a_*(x)-x'\gamma .
\end{equation}
Here $a_*$ is the average of the two conditional means at the cutoff, and $r_\gamma$ is the approximation error from using $x'\gamma$ for that average. The two limiting joint distributions of the outcome and covariates identify $a_*$ almost everywhere under the common covariate distribution. Denote half the conditional mean effect and the disturbance in treatment state $d$ by
\[
 \Delta_t=\tfrac12\bigl[m(1,u_0,X_t(u_0))-m(0,u_0,X_t(u_0))\bigr],\qquad
 \nu_{d,t}=\sigma_Y(d,u_0,X_t(u_0))\varepsilon_t .
\]

\begin{proposition}\label{prop:sources}
Under Assumptions~\ref{Assumption_continuity}--\ref{Assumption_bandwdith}, every common adjustment coefficient $\gamma\in\mathbb R^p$ satisfies
\begin{equation}\label{eq:function}
 \frac{V_\tau(\gamma)}{\mathcal V_K}
 =\tfrac12 \operatorname{LRV}[\nu_{0,t}] + \tfrac12 \operatorname{LRV}[\nu_{1,t}]
 +\operatorname{LRV}[\Delta_t] + \operatorname{LRV}[r_\gamma(X_t(u_0))] .
\end{equation}
Replacing $\operatorname{LRV}$ by $\operatorname{Var}$ on the right gives the average single-period variance of the two adjusted outcomes.
\end{proposition}

After subtracting $X_t(u_0)'\gamma$, the conditional means are $r_\gamma(X_t(u_0))-\Delta_t$ on the left and $r_\gamma(X_t(u_0))+\Delta_t$ on the right. Sequence independence makes each disturbance uncorrelated with both $r_\gamma(X_t(u_0))$ and $\Delta_t$ at every lag.
The first two terms in \eqref{eq:function} capture variation in the disturbances and the third captures heterogeneity in the conditional mean effect. A common adjustment leaves both the disturbances and the difference between the conditional means unchanged. It can therefore improve precision only by reducing $\operatorname{LRV}[r_\gamma(X_t(u_0))]$. With the conditional means and the covariate process fixed, changing either scale function affects only the disturbance term, leaving the minimizers of both variance criteria and the difference $V_\tau(\gamma_1)-V_\tau(\gamma_2)$ unchanged.

In conventional RD with independent observations, \citet{Noack2026} show that precision improves as the variance of the approximation error falls. In RDiT, the approximation target remains the average of the two conditional means at the cutoff. Serial dependence, however, makes the long-run variance of the approximation error the relevant criterion.

\subsection{Optimal linear adjustment}
By Proposition~\ref{prop:sources}, the optimal common linear adjustment minimizes $\operatorname{LRV}[r_\gamma(X_t(u_0))]$ over $\gamma\in\mathbb R^p$. The following proposition gives the optimal adjustment coefficient and the corresponding minimum asymptotic variance.

\begin{proposition}\label{prop:optimal}
Suppose Assumptions~\ref{Assumption_continuity}--\ref{Assumption_bandwdith} hold and $\Omega_{XX}$ is positive definite. Among common linear adjustments, the unique optimal coefficient and the corresponding minimum asymptotic variance are
\begin{equation}\label{eq:opt}
 \gamma^* = \Omega_{XX}^{-1}\bar\Omega_{XY}, \quad V_\tau(\gamma^*) = \mathcal V_K\bigl(\bar\Omega_{YY} - \bar\Omega_{XY}'\Omega_{XX}^{-1}\bar\Omega_{XY}\bigr).
\end{equation}
For any common adjustment coefficient $\gamma$, the efficiency gain from using $\gamma^*$ is
\begin{equation}\label{eq:loss}
 V_\tau(\gamma)-V_\tau(\gamma^*)=\mathcal V_K(\gamma-\gamma^*)'\Omega_{XX}(\gamma-\gamma^*)\ge0 .
\end{equation}
\end{proposition}
In the joint Gaussian limit of Theorem~\ref{thm:general}(ii), $\gamma^*$ is the coefficient from projecting the centered outcome component on the covariate components. Setting $\gamma=0$ in \eqref{eq:loss} gives the gain over no adjustment, $\mathcal V_K\bar\Omega_{XY}'\Omega_{XX}^{-1}\bar\Omega_{XY}$, which is strictly positive if and only if $\bar\Omega_{XY}\ne0$. If $\Omega_{XX}$ is singular, the optimal adjustment coefficient might not be unique.

\subsection{Efficiency loss of pooled WLS}\label{sec:pooledloss}
A common approach in RD is to estimate the adjustment coefficient by pooled weighted least squares (WLS) \citep{Calonico2014,Calonico2019,Alexander2023}. Pooled WLS allows separate intercepts and time slopes on the two sides but imposes a common covariate coefficient. Let $\hat Y_{t,T}$ and $\hat X_{t,T}$ be the fitted values from the separate regressions in Section~\ref{sec:estimation}. After removing the fitted lines, pooled WLS estimates the common coefficient from the residuals on both sides,
\[
 \hat\gamma_0=\arg\min_{\gamma\in\mathbb R^p}
 \sum_{t=1}^T K_h(u_t-u_0)
 \bigl[(Y_{t,T}-\hat Y_{t,T})-(X_{t,T}-\hat X_{t,T})'\gamma\bigr]^2 .
\]
For fixed $\gamma$, the local fit to $Y_{t,T}-X_{t,T}'\gamma$ on side $s$ has intercept $\hat a_{Y,s}-\hat a_{X,s}'\gamma$. Thus the difference between the pooled WLS intercepts is $\hat\tau(\hat\gamma_0)$ when the design has full rank. We set the coefficients of any rank-deficient fit to zero.

The probability limit of $\hat\gamma_0$ depends only on lag-zero moments. Throughout the paper, comparisons involving pooled WLS assume that $\operatorname{Var}[X_t(u_0)]$ is positive definite. The symmetric kernel and common bandwidth give equal limiting weight to the two sides. Appendix~\ref{app:pooled} shows that
\begin{equation}\label{gamma}
 \hat\gamma_0\xrightarrow{p}\gamma_0 =\operatorname{Var}[X_t(u_0)]^{-1}
 \tfrac12\bigl[\operatorname{Cov}[X_t(u_0),Y_t(0,u_0)]
 +\operatorname{Cov}[X_t(u_0),Y_t(1,u_0)]\bigr].
\end{equation}
Thus $\gamma_0$ minimizes the average single-period variance of the two adjusted outcomes at the cutoff.

Pooled WLS and the optimal linear adjustment approximate the same function $a_*$. They differ in how they measure the approximation error. By Proposition~\ref{prop:sources},
\begin{equation}\label{eq:criteria}
 \begin{aligned}
 \gamma_0&=\arg\min_\gamma\operatorname{Var}[r_\gamma(X_t(u_0))]
          &&\text{if } \operatorname{Var}[X_t(u_0)]\succ0,\\
 \gamma^*&=\arg\min_\gamma\operatorname{LRV}[r_\gamma(X_t(u_0))]
          &&\text{if } \Omega_{XX}\succ0.
 \end{aligned}
\end{equation}
The separate intercepts absorb any additive constant in $r_\gamma$, so neither criterion penalizes its mean.

Relative to no adjustment, pooled WLS weakly reduces the single-period variance of the approximation error. By \eqref{eq:function}, it makes the jump estimator less precise exactly when the increase in the sum of the nonzero-lag autocovariances of that error exceeds the reduction in its single-period variance. 
However, even when pooled WLS improves on no adjustment, it can fall short of the optimal linear adjustment. To measure the loss relative to $\gamma^*$, suppose $\Omega_{XX}$ is positive definite as in Proposition~\ref{prop:optimal} and write
\[
 r_{\gamma_0}(X_t(u_0))=X_t(u_0)'(\gamma^*-\gamma_0)+r_{\gamma^*}(X_t(u_0)).
\]
Since $\operatorname{LRV}[X_t(u_0),r_{\gamma^*}(X_t(u_0))]=0$, the cross term vanishes when we take long-run variances. Thus
\begin{equation}\label{eq:approxvar}
 \operatorname{LRV}[r_{\gamma_0}(X_t(u_0))]
 =\operatorname{LRV}[X_t(u_0)'(\gamma^*-\gamma_0)]
 +\operatorname{LRV}[r_{\gamma^*}(X_t(u_0))].
\end{equation}
The first term is the reduction in the long-run variance of the approximation error from replacing $\gamma_0$ with $\gamma^*$. By \eqref{eq:function}, multiplying it by $\mathcal V_K$ gives the efficiency loss $V_\tau(\gamma_0)-V_\tau(\gamma^*)$. The second term is the minimum attainable long-run variance of the approximation error. Either term can vanish while the other is positive, as illustrated in Appendix~\ref{app:cases}.

\section{Inference}\label{sec:inference}

\subsection{Long-run covariance estimation}\label{sec:hac}
We use estimates of the two one-sided long-run covariance matrices of the outcome and covariates to compute the standard error of the adjusted jump estimator. When $\Omega_{XX}$ is positive definite, we also use these matrices to estimate $\gamma^*$ in \eqref{eq:opt} without fitting $m(0,u_0,\cdot)$ or $m(1,u_0,\cdot)$ as functions of the covariates.

For bandwidth $h$, let $\hat W_t=(Y_{t,T}-\hat Y_{t,T},(X_{t,T}-\hat X_{t,T})')'$ collect the residuals from the separate local linear regressions in Section~\ref{sec:estimation}. With $K$ supported on $[-1,1]$, take two HAC windows of $\lfloor Th\rfloor$ observations each,
\[
 I_-=\bigl\{t_0-\lfloor Th\rfloor,\ldots,t_0-1\bigr\},\qquad I_+=\bigl\{t_0,\ldots,t_0+\lfloor Th\rfloor-1\bigr\}.
\]
For a symmetric lag kernel $\kappa$ and a positive integer $L$, the estimate on side $s$ is
\begin{equation}\label{eq:hac}
 \widehat\Omega_s=\frac{1}{\lfloor Th\rfloor}\sum_{t,i\in I_s}\kappa\Bigl(\frac{t-i}{L}\Bigr)\hat W_t\hat W_i'
 =\begin{pmatrix}\widehat\Omega_{YY,s}&\widehat\Omega_{XY,s}'\\\widehat\Omega_{XY,s}&\widehat\Omega_{XX,s}\end{pmatrix}.
\end{equation}
Both $\widehat\Omega_{XX,-}$ and $\widehat\Omega_{XX,+}$ estimate $\Omega_{XX}$. Averaging corresponding blocks gives $\widehat\Omega_{XX}$, $\widehat{\bar\Omega}_{XY}$ and $\widehat{\bar\Omega}_{YY}$. Even when the conditional mean effect at the cutoff is constant across covariate values, estimating the standard error generally requires both sides (Appendix~\ref{app:sources}).

With a full-rank design, pooled WLS further subtracts $(X_{t,T}-\hat X_{t,T})'\hat\gamma_0$ from $Y_{t,T}-\hat Y_{t,T}$. Using the pooled WLS residual in \eqref{eq:hac} would therefore subtract $\widehat\Omega_{XX}\hat\gamma_0$ from $\widehat{\bar\Omega}_{XY}$ and yield an estimate of $\bar\Omega_{XY}-\Omega_{XX}\gamma_0$.

\begin{proposition}\label{prop:hac}
Suppose Assumptions~\ref{Assumption_continuity}--\ref{Assumption_bandwdith} hold and the lag kernel satisfies the conditions in Appendix~\ref{app:kernel}. One of these conditions, oracle consistency, means that the HAC estimator would be consistent if we observed the centered stationary process at the cutoff. Let $L$ be deterministic with
\begin{equation}
 L\longrightarrow\infty,\qquad L/(Th)\longrightarrow0,\qquad Lh^4\longrightarrow0 .
 \label{eq:rates}
\end{equation}
Then $\widehat\Omega_s$ is positive semidefinite in finite samples and $\widehat\Omega_s\xrightarrow{p}\Omega_s$ on each side. Hence
\begin{equation}\label{eq:lrvcons}
 \bigl(\widehat\Omega_{XX},\widehat{\bar\Omega}_{XY},\widehat{\bar\Omega}_{YY}\bigr)
 \xrightarrow{p}\bigl(\Omega_{XX},\bar\Omega_{XY},\bar\Omega_{YY}\bigr).
\end{equation}
\end{proposition}

The lag span $L$ grows to capture dependence at longer lags while remaining small relative to the local sample size $Th$. The last condition in \eqref{eq:rates}, $Lh^4\to0$, controls the effect of estimating the local trends. Curvature leaves a deterministic error of order $h^2$ in each fitted mean. Products of these errors contribute $O(h^4)$ per lag, and the absolute lag weights sum to $O(L)$. Since $Lh^4=(L/(Th))Th^5$, the condition follows from $L/(Th)\to0$ whenever $h=O(T^{-1/5})$. In particular, HAC consistency allows $h\asymp T^{-1/5}$.

Appendix~\ref{app:hacproof} bounds the remaining terms and shows that the local stationarity approximation imposes no further rate restriction. The Bartlett kernel $\kappa(x)=(1-|x|)_+$ \citep{Newey1987} satisfies the lag kernel conditions under Assumptions~\ref{Assumption_exogeneity} and~\ref{Assumption_mixing}, without a fourth-moment assumption. For any other lag kernel, the conditions in Appendix~\ref{app:kernel} must be verified separately.

\subsection{Feasible optimal adjustment and confidence intervals}\label{sec:ci}
If $\Omega_{XX}$ is positive definite, \eqref{eq:lrvcons} implies that $\widehat\Omega_{XX}$ is nonsingular with probability tending to one. By \eqref{eq:opt},
\[
 \hat\gamma^*=\widehat\Omega_{XX}^{-1}\widehat{\bar\Omega}_{XY}\xrightarrow{p}\gamma^*.
\]
Set $\hat\gamma^*=0$ if the estimated block is singular. The resulting feasible optimal estimator is $\hat\tau(\hat\gamma^*)$.

For inference on $\tau$, maintain Assumptions~\ref{Assumption_continuity}--\ref{Assumption_bandwdith} and suppose that \eqref{eq:lrvcons} holds. We treat the bandwidths and lag span as deterministic. For any $\hat\gamma\xrightarrow{p}\gamma$, we estimate the asymptotic variance $V_\tau(\gamma)$ and, when the estimate is nonnegative, the standard error of the jump estimator by
\[
 \widehat V_\tau(\hat\gamma)
 =\mathcal V_K\Bigl(\widehat{\bar\Omega}_{YY}
 -2\hat\gamma'\widehat{\bar\Omega}_{XY}+\hat\gamma'\widehat\Omega_{XX}\hat\gamma\Bigr)
 \xrightarrow{p} V_\tau(\gamma),\qquad
 \widehat{\mathrm{se}}\bigl(\hat\tau(\hat\gamma)\bigr)=\sqrt{\widehat V_\tau(\hat\gamma)/(Th)} .
\]
Under the conditions of Proposition~\ref{prop:hac}, the HAC estimator in \eqref{eq:hac} yields $\widehat V_\tau(\hat\gamma)\ge0$ in finite samples for every $\hat\gamma$. Studentization requires $V_\tau(\gamma)>0$, which by \eqref{eq:time} holds exactly when the adjusted outcome has positive long-run variance on at least one side. Let $z_{1-\alpha/2}=\Phi^{-1}(1-\alpha/2)$ for $0<\alpha<1$.

With undersmoothing ($Th^5\to0$), Theorem~\ref{thm:general}(iii) and Slutsky's theorem give
\[
 \frac{\hat\tau(\hat\gamma)-\tau}
 {\widehat{\mathrm{se}}\bigl(\hat\tau(\hat\gamma)\bigr)}
 \xrightarrow{d}N(0,1).
\]
Hence the following interval has limiting coverage $1-\alpha$
\[
 \hat\tau(\hat\gamma)\ \pm\ z_{1-\alpha/2}\,\widehat{\mathrm{se}}\bigl(\hat\tau(\hat\gamma)\bigr).
\]

At $h\asymp T^{-1/5}$, the leading bias can be of the same order as the standard error. To account for this bias, we use the bias-corrected jump estimator $\hat\tau^{\mathrm{bc}}(\hat\gamma)$ defined in Appendix~\ref{app:bc}. The weights $\ell^{\mathrm{bc}}_{t,T}$ in Proposition~\ref{prop:rbc} combine the local linear fit at $h$ and a local quadratic fit at a pilot bandwidth $b$, both using $\hat\gamma$. When $b=h$ and both fits have full rank on each side, $\hat\tau^{\mathrm{bc}}(\hat\gamma)$ equals the difference between the two local quadratic intercepts.
We continue to estimate the average long-run variance of the two adjusted outcomes by $\widehat V_\tau(\hat\gamma)/\mathcal V_K$, using the HAC estimates based on local linear residuals at bandwidth $h$ as in Section~\ref{sec:hac}. In the variance formula, we replace $\mathcal V_K/(Th)$ by $\sum_t(\ell^{\mathrm{bc}}_{t,T})^2$, summing over observations used in either fit. This accounts for the sampling variability of the bias estimate and its covariance with the local linear jump estimator.
If $b\to0$, $h/b=O(1)$ and $Th^5b^2\to0$, Theorem~\ref{thm:rbc} and Slutsky's theorem give limiting coverage $1-\alpha$ for the robust bias-corrected confidence interval
\[
 \hat\tau^{\mathrm{bc}}(\hat\gamma)\ \pm\
 z_{1-\alpha/2}\sqrt{\frac{\widehat V_\tau(\hat\gamma)}{\mathcal V_K}
         \sum_t(\ell^{\mathrm{bc}}_{t,T})^2}.
\]

For given $h$ and $b$, $\gamma^*$ remains optimal after bias correction when $\Omega_{XX}$ is positive definite because the weights $\ell^{\mathrm{bc}}_{t,T}$ do not depend on $\gamma$. If in addition $V_\tau(\gamma^*)>0$, we recommend reporting the local linear point estimate $\hat\tau(\hat\gamma^*)$ at $h\asymp T^{-1/5}$ and centering the robust bias-corrected confidence interval at $\hat\tau^{\mathrm{bc}}(\hat\gamma^*)$.

\section{Conclusion}\label{sec:conclusion}
Even when pooled WLS lowers the average single-period variance of the adjusted outcomes, it can yield a less precise jump estimate than no adjustment. The efficiency gain from replacing pooled WLS with the optimal common linear adjustment is proportional to the reduction in the long-run variance of the approximation error. We can estimate the optimal coefficient and the standard error of the adjusted jump estimator from the two one-sided long-run covariance matrices without fitting either conditional mean as a function of the covariates.

\begin{samepage}
A smooth function of rescaled time cannot capture shifts in the mean that recur every fixed number of periods. Periodic stationarity offers one way to accommodate such patterns. Within the smooth model, a further question is how choosing the bandwidth from the data affects coverage under serial dependence, including the rate at which coverage errors vanish.\par
\end{samepage}

\appendix
\section{Local Stationarity and Asymptotic Theory}\label{proofmain}
\subsection{Continuity under local stationarity}\label{app:local}
By Markov's inequality and Assumption~\ref{Assumption_continuity}, for any $x>0$,
\[
 \mathbb P\bigl(\|H_t(d,u)-H_t(d,v)\|>x\bigr)
 \le C x^{-\rho}|u-v|^\rho .
\]
As $u\to v$, uniform integrability upgrades convergence in probability to convergence in $L^1$. Taking expectations of the coordinates of $H_t(d,u)$ gives continuity of $m_d$ and $g$ without conditioning on the covariates. This argument allows the distribution of $X_t(u)$ to vary with $u$ and requires no density for the covariates.

We give sufficient conditions for Assumption~\ref{Assumption_continuity} under the location-scale model for the potential outcomes. Suppose that for all $u,v\in\mathcal U$,
\[
 \|X_t(u)-X_t(v)\|\le L_t|u-v|\quad\text{a.s.},\qquad
 L_t\ge0,\qquad \sup_t\mathbb E[L_t^{2+\delta}]<\infty,
\]
where $\delta$ is as in Assumption~\ref{Assumption_mixing}. Suppose also that for some $r\ge0$, all $u,v\in\mathcal U$, all $x,y\in\mathbb R^p$ and each $d\in\{0,1\}$,
\[
 |m(d,u,x)-m(d,v,y)|+|\sigma_Y(d,u,x)-\sigma_Y(d,v,y)|
 \le C\bigl(1+\|x\|^r+\|y\|^r\bigr)\bigl(|u-v|+\|x-y\|\bigr).
\]
Let $B_t=1+\|X_t(u_0)\|+L_t$. For each $u\in\mathcal U$, $\|X_t(u)\|\le B_t$ almost surely. Substituting $X_t(u)$ and $X_t(v)$ in the preceding inequality and using the common shock gives
\[
 \|H_t(d,u)-H_t(d,v)\|
 \le C B_t^{r+1}(1+|\varepsilon_t|)|u-v| .
\]
By H\"older's inequality, the moment bounds in Assumption~\ref{Assumption_mixing} and the bound on $L_t$ imply that the random coefficient has a uniformly bounded $\rho$th moment for $0<\rho\le (2+\delta)/(r+2)$. The uniform $(2+\delta)$th moments of $Y_t(d,u)$ and $X_t(u)$ also imply uniform integrability of $\|H_t(d,u)\|$.

\subsection{Local linear weights and smoothing bias}\label{app:weights}
On each side, replacing $z_t$ by $|z_t|$ leaves the fitted intercept unchanged. For $j=0,1,2,3$, let
\[
 S_{j,s}=\frac{1}{Th}\sum_{t\text{ on side }s}|z_t|^j K(z_t),
 \qquad \mu_j^+=\int_0^\infty z^jK(z)\,dz .
\]
All sums over observations are restricted to the sample. When the two local fits have full rank, solving the normal equations in Section~\ref{sec:estimation} gives, for $t$ on side $s$,
\[
 \ell_{t,T}=\pm\frac{K(z_t)}{Th}
   \frac{S_{2,s}-S_{1,s}|z_t|}{S_{0,s}S_{2,s}-S_{1,s}^2},
\]
with a positive sign on the right and a negative sign on the left. Reproduction of constants and linear functions on each side gives
\[
 \sum_{t\ge t_0}\ell_{t,T}=1,\qquad
 \sum_{t<t_0}\ell_{t,T}=-1,\qquad
 \sum_{t\ge t_0}\ell_{t,T}z_t=\sum_{t<t_0}\ell_{t,T}z_t=0.
\]

The mesh in $z_t$ is $1/(Th)$. By kernel symmetry and piecewise Lipschitz continuity, $S_{j,s}=\mu_j^++O((Th)^{-1})$ on both sides. The limiting moment matrix for the intercept and slope is positive definite because a nonzero polynomial cannot vanish on a set of positive kernel mass. Thus both fits have full rank for all sufficiently large $T$, and uniformly in the window,
\[
 Th\ell_{t,T}=\psi(z_t)+O\bigl((Th)^{-1}\bigr),\qquad
 \psi(z)=\frac{\mu_2^+-\mu_1^+z}
 {\mu_0^+\mu_2^+-(\mu_1^+)^2}K(z)\quad(z\ge0),
\]
where $\psi(-z)=-\psi(z)$ for $z>0$. The weights vanish outside the window. Both the intercept and slope weights in the regressions on $z_t$ are bounded by $C/(Th)$ in absolute value. Hence $\sum_t|\ell_{t,T}|\le C$ and $Th\sum_t|\ell_{t,T}\ell_{t+k,T}|\le C$ for every $k$.
The constants in Section~\ref{sec:asymptotics} are
\[
 \begin{aligned}
 \mathcal B_K&=\int_0^\infty \psi(z)z^2\,dz
  =\frac{(\mu_2^+)^2-\mu_1^+\mu_3^+}{\mu_0^+\mu_2^+-(\mu_1^+)^2},\\
 \mathcal V_K&=\int\psi(z)^2\,dz>0.
 \end{aligned}
\]
Thus for a function $f_s$ with the Taylor remainder in Assumption~\ref{Assumption_smooth},
\begin{equation}\label{meanexp}
 \sum_{t\text{ on side }s}\ell_{t,T}f_s(u_t)
 =\pm\bigl[f_s(u_0)+h^2 \mathcal B_K f_s''(u_0)/2\bigr]
   +O(h^3+h/T),
\end{equation}
where the sign is positive on the right and negative on the left. Only the quadratic term needs a Riemann approximation.

\subsection{Joint mixing and covariance bounds}\label{app:mixing}
\begin{lemma}\label{lem:mixing}
Under Assumption~\ref{Assumption_exogeneity}, for every $k\ge1$,
\[
 \max\{\alpha_\varepsilon(k),\alpha_X(k)\}
 \le\alpha(k)\le\alpha_\varepsilon(k)+\alpha_X(k).
\]
\end{lemma}

\begin{proof}
The lower bound follows by restricting both events to a single process. For the upper bound, let $I$ and $J$ be indicators of events in $\mathcal F_{-\infty:t}$ and $\mathcal F_{t+k:\infty}$, respectively. Conditioning on $\mathcal E=\sigma(\varepsilon_s:s\in\mathbb Z)$ gives
\[
 \operatorname{Cov}[I,J]
 =\mathbb{E}\bigl[\operatorname{Cov}[I,J\mid\mathcal E]\bigr]
 +\operatorname{Cov}\bigl[\mathbb{E}[I\mid\mathcal E],\mathbb{E}[J\mid\mathcal E]\bigr].
\]
By Assumption~\ref{Assumption_exogeneity}, conditioning on $\mathcal E$ leaves the joint law of $\{X_s(u):s\in\mathbb Z,\,u\in\mathcal U\}$ unchanged. Thus the first term is bounded in absolute value by $\alpha_X(k)$. The conditional probabilities $a_1=\mathbb{P}(I=1\mid\mathcal E)$ and $a_2=\mathbb{P}(J=1\mid\mathcal E)$ are measurable with respect to $\mathcal F^\varepsilon_{-\infty:t}$ and $\mathcal F^\varepsilon_{t+k:\infty}$, respectively. Since $a_1,a_2\in[0,1]$,
\[
 \bigl|\operatorname{Cov}[a_1,a_2]\bigr|
 =\left|\int_0^1\!\int_0^1
 \operatorname{Cov}\bigl[\mathbf{1}(a_1>x),\mathbf{1}(a_2>y)\bigr]\,dx\,dy\right|
 \le \alpha_\varepsilon(k).
\]
Taking the supremum over the two events and $t$ proves the upper bound.
\end{proof}

For $q=\delta/(2+\delta)$, the upper bound gives $\alpha(k)^q\le\alpha_\varepsilon(k)^q+\alpha_X(k)^q$. Under Assumption~\ref{Assumption_mixing} the joint coefficients therefore satisfy $\sum_{k\ge1}\alpha(k)^q<\infty$. For $F_t$ measurable with respect to $\mathcal F_{t:t}$ and $G_{t+k}$ measurable with respect to $\mathcal F_{t+k:t+k}$, the mixing covariance inequality gives, for $k\ge1$,
\[
 \bigl|\operatorname{Cov}[F_t,G_{t+k}]\bigr|
 \leq C\|F_t\|_{2+\delta}\|G_{t+k}\|_{2+\delta}\,\alpha(k)^{\delta/(2+\delta)}.
\]
For completeness, normalize the two norms to one and truncate both variables at magnitude $M\geq1$. The covariance of the bounded parts is at most $4M^2\alpha(k)$ by integration of indicators. The remaining terms are bounded by $CM^{-\delta}$ by H\"older's and Markov's inequalities on the two tail events. Taking $M=\alpha(k)^{-1/(2+\delta)}$ gives the bound, with independence covering $\alpha(k)=0$.

Consequently, at times $t$ and $t+k$, centered coordinates of the associated processes have a common summable covariance bound $c(k)$, uniform in $T$, the treatment states and the rescaled times in $\mathcal U$. We use the moment bound at zero and symmetry for negative lags. The bound also holds, up to a constant, for fixed-dimensional linear combinations formed at each time point with bounded coefficients.

\subsection{Proof of Theorem~\ref{thm:general}}\label{app:general}
For each $x>0$, the probability bound in Appendix~\ref{app:local} gives $\Pr(\|H_t(d,u)-H_t(d,u_0)\|>x)\le C(h/x)^\rho$ for both treatment states and all $|u-u_0|\le Ch$. By Assumption~\ref{Assumption_mixing}, the differences have uniformly bounded $(2+\delta)$th moments. Uniform integrability of their squared norms therefore gives
\[
 \sup_{d,\,|u-u_0|\le Ch}\mathbb E\|H_t(d,u)-H_t(d,u_0)\|^2=o(1).
\]
In particular, for $e_{t,T}=H_t(D_t,u_t)-H_t(D_t,u_0)$ we have $\sup_t\mathbb E\|e_{t,T}\|^2=o(1)$ over the window. For each treatment state, fixed-lag covariances are continuous at $u_0$ by Cauchy--Schwarz, and so are their sums by the summable bound $c(k)$ in Appendix~\ref{app:mixing}.

Let $\chi_t$ be any fixed linear combination of the coordinates of $e_{t,T}-\mathbb E[e_{t,T}]$.
At each fixed lag the covariances of $\chi_t$ tend uniformly to zero for pairs in the kernel window, by Cauchy--Schwarz. For all lags they are bounded by $4c(k)$. Since
$Th\sum_t|\ell_{t,T}\ell_{t+k,T}|\leq C$, dominated convergence yields
\begin{equation}\label{freeze}
 Th\operatorname{Var}\left[\sum_t\ell_{t,T}\chi_t\right]=o(1).
\end{equation}
Since $X_{t,T}=X_t(u_t)$ and $Y_{t,T}(d)=Y_t(d,u_t)$, \eqref{freeze} suffices to replace the centered fluctuations by their stationary counterparts at $u_0$. In \eqref{meanexp}, we still evaluate $m_{D_t}$ and $g$ at $u_t$.

We now expand the two estimated jumps. Separating the covariate mean from the centered observations gives
\[
 \hat\tau_X=\sum_t\ell_{t,T}g(u_t)
 +\sum_t\ell_{t,T}\bigl[X_t(u_t)-g(u_t)\bigr].
\]
Applying \eqref{meanexp} to the first sum and \eqref{freeze} to the second gives
\[
 \hat\tau_X
 =\sum_t\ell_{t,T}\bigl[X_t(u_0)-g(u_0)\bigr]
 +O(h^3+h/T)+o_p\bigl((Th)^{-1/2}\bigr).
\]
Both the constant and the leading quadratic terms cancel across sides. Applying \eqref{meanexp} to $m_0$ and $m_1$ and using \eqref{freeze} for the centered outcomes gives
\[
 \hat\tau_Y
 =\tau+B_Y+\sum_t\ell_{t,T}\bigl[Y_t(D_t,u_0)-m_{D_t}(u_0)\bigr]
 +O(h^3+h/T)+o_p\bigl((Th)^{-1/2}\bigr).
\]
The covariance bound and $\sum_t\ell_{t,T}^2=O((Th)^{-1})$ make each centered sum $O_p((Th)^{-1/2})$ componentwise. Since $B_Y=O(h^2)$, \eqref{eq:jump} gives part (i) for every $\hat\gamma=O_p(1)$. For parts (ii) and (iii) assume $Th^7\to0$. Then $\sqrt{Th}\,(h^3+h/T)=\sqrt{Th^7}+\sqrt{h^3/T}=o(1)$ and $\sqrt{Th}\,\hat\tau_X=O_p(1)$.

To obtain the joint limit in part (ii), we calculate the limiting variance of an arbitrary linear combination of the two jumps. For fixed $a\in\mathbb R$ and $\eta\in\mathbb R^p$, let
\[
 R_t=a\bigl[Y_t(D_t,u_0)-m_{D_t}(u_0)\bigr]
     +\eta'\bigl[X_t(u_0)-g(u_0)\bigr].
\]
By the two expansions above,
\[
 \sqrt{Th}\bigl[a(\hat\tau_Y-\tau-B_Y)+\eta'\hat\tau_X\bigr]
 =\sqrt{Th}\sum_t\ell_{t,T}R_t+o_p(1).
\]
Grouping pairs of observations by their lag $k=j-t$ gives
\begin{align*}
 Th\operatorname{Var}\left[\sum_t\ell_{t,T}R_t\right]
 &=Th\sum_t\sum_j\ell_{t,T}\ell_{j,T}\operatorname{Cov}[R_t,R_j]\\
 &=Th\sum_{k=1-T}^{T-1}\ \sum_{t:\,1\le t+k\le T}
 \ell_{t,T}\ell_{t+k,T}\operatorname{Cov}[R_t,R_{t+k}].
\end{align*}
For pairs on the same side $s$, stationarity at $u_0$ implies that $\operatorname{Cov}[R_t,R_{t+k}]$ depends only on $s$ and $k$. Write $\operatorname{LRV}_s[R]$ for the sum of these covariances over all lags, holding the treatment state fixed. Expanding each covariance and reversing the lag in one of the two cross terms gives
\[
 \operatorname{LRV}_s[R]
 =a^2\Omega_{YY,s}+\eta'\Omega_{XX}\eta
 +2a\,\eta'\Omega_{XY,s}.
\]
Since $\psi(-z)=-\psi(z)$ for $z>0$ and $\int \psi(z)^2\,dz=\mathcal V_K$, the integral of $\psi^2$ on each side is $\mathcal V_K/2$. For fixed $k$, a Riemann approximation gives
\[
 Th\!\!\sum_{\substack{t,\,t+k\\\text{on side }s}}\!\!\ell_{t,T}\ell_{t+k,T}
 \ \longrightarrow\ \int_{\text{side }s}\psi(z)^2\,dz=\tfrac12\mathcal V_K.
\]
The shift $k/(Th)$ vanishes, and only finitely many kernel discontinuities need be excluded from the pointwise limit. The absolute weight sums after scaling are bounded uniformly in $k$, so the covariance tail beyond any $K_0$ is bounded by $C\sum_{|k|>K_0}c(k)$. The limiting contribution from side $s$ is therefore $\operatorname{LRV}_s[R]\,\mathcal V_K/2$. At positive lag $k$, at most $\min(k,CTh)$ nonzero pairs straddle the cutoff. The absolute contribution of cross-cutoff pairs is bounded by
\[
 \frac C{Th}\sum_{k\geq1}\min(k,CTh)c(k)\longrightarrow0
\]
by dominated convergence. Adding the two contributions gives
\[
 \lim_{T\to\infty} Th\operatorname{Var}\left[\sum_t\ell_{t,T}R_t\right]
 =\left(a^2\bar\Omega_{YY}
 +2a\,\eta'\bar\Omega_{XY}+\eta'\Omega_{XX}\eta\right)\mathcal V_K.
\]

We prove asymptotic normality by approximating the weights with a step function. To control the error, we use the covariance bound to obtain, for any deterministic coefficients $\lambda_t$,
\[
 \mathbb{E}\left|\sum_t \lambda_tR_t\right|^2\leq
 \left(\sum_{k=-\infty}^{\infty}c(k)\right)\sum_t \lambda_t^2.
\]
Thus we can replace $Th\ell_{t,T}$ by $\psi(z_t)$ in the normalized sum. The resulting approximation error is $o_p(1)$. Partition the window into $J$ intervals with the cutoff as a boundary. Approximate $\psi$ by a bounded step function $\psi^{[J]}$ on this partition, setting it to zero outside the window. The limit superior of the mean squared approximation error is bounded by $C\int(\psi-\psi^{[J]})^2$, by the same inequality and Riemann approximation. Choose partitions making this bound tend to zero.

For fixed $J$ intervals, omit $\bigl\lfloor\sqrt{Th}\bigr\rfloor$ observations at each internal boundary, including the cutoff. The omitted sum divided by $\sqrt{Th}$ tends to zero in mean square. By the mixing bound for bounded functions, the joint characteristic function of the remaining interval sums differs from the product of the marginal characteristic functions by at most $CJ\alpha\Bigl(\bigl\lfloor\sqrt{Th}\bigr\rfloor\Bigr)=o(1)$, iterating over the gaps.
Each interval lies on one side $s$ of the cutoff. If $\operatorname{LRV}_s[R]>0$, the joint mixing and moment bounds above allow us to apply \citet[Theorem 1.7]{Ibragimov1962} to $R_t$ with the treatment state fixed on that side. If $\operatorname{LRV}_s[R]=0$, the normalized sum converges to zero in mean square because the covariances are absolutely summable. The interval length in observations divided by $Th$ tends to its length in $z$. Hence the step-weighted sum has a centered normal limit with variance
\[
 \operatorname{LRV}_-[R]\int_{-\infty}^0\psi^{[J]}(z)^2\,dz
 +\operatorname{LRV}_+[R]\int_0^\infty\psi^{[J]}(z)^2\,dz.
\]
As the partition mesh tends to zero, the approximation error vanishes in mean square in the iterated limit, and the variance converges to the quadratic form in $(a,\eta)$ derived above. The Cram\'er--Wold theorem gives the joint normal limit of $\sqrt{Th}(\hat\tau_Y-\tau-B_Y,\hat\tau_X')'$ in Theorem~\ref{thm:general}.

For part (iii), $\hat\gamma\xrightarrow{p}\gamma$ and part (ii) imply
\[
 \sqrt{Th}\bigl[\hat\tau(\hat\gamma)-\hat\tau(\gamma)\bigr]
 =-\bigl(\sqrt{Th}\,\hat\tau_X\bigr)'(\hat\gamma-\gamma)=o_p(1).
\]
Projecting the joint limit onto $(1,-\gamma')$ and applying Slutsky's theorem gives \eqref{eq:general}. Taking $a=1$ and $\eta=-\gamma$ in the variance calculation gives both representations in \eqref{eq:time}. Finally, $\sqrt{Th}\,B_Y=\sqrt{Th^5}\,\beta_\tau$ vanishes if $Th^5\to0$.

\section[Further Results and Proofs for Covariate Adjustment]{Further Results and Proofs for Covariate Adjustment}\label{app:eff}
\subsection{Variance decomposition and proof of Proposition~\ref{prop:sources}}\label{app:sources}
Assumptions~\ref{Assumption_continuity} and~\ref{Assumption_anticipation} give the two one-sided limits
\[
 \begin{aligned}
 (Y_{t,T},X_{t,T})&\xrightarrow{d}\bigl(Y_t(0,u_0),X_t(u_0)\bigr)
      &&\text{as } u_t\uparrow u_0,\\
 (Y_{t,T},X_{t,T})&\xrightarrow{d}\bigl(Y_t(1,u_0),X_t(u_0)\bigr)
      &&\text{as } u_t\downarrow u_0 .
 \end{aligned}
\]
The limiting laws have a common covariate distribution by Assumption~\ref{Assumption_covariate}. Under Assumption~\ref{Assumption_exogeneity}, conditioning within these laws identifies both $m(0,u_0,x)$ and $m(1,u_0,x)$ for almost every $x$ under that distribution, and thus $a_*$ in \eqref{eq:identified}. We take the limits of the joint distributions before conditioning on $X$, since weak convergence alone does not imply convergence of conditional means at each fixed $x$. Identification allows discrete, continuous or mixed covariates and requires no smoothness of $a_*$.

For any square-integrable $f(X_t(u_0))$, Assumption~\ref{Assumption_exogeneity} gives
\[
 \mathbb E[f(X_t(u_0))\nu_{d,t+k}]
 =\mathbb E\bigl[f(X_t(u_0))\mathbb E[\nu_{d,t+k}\mid\mathcal G_X]\bigr]=0
 \qquad (k\in\mathbb Z).
\]
By conditional Jensen's inequality, $\|m(d,u_0,X_t(u_0))\|_{2+\delta}\le\|Y_t(d,u_0)\|_{2+\delta}$ and $\|\nu_{d,t}\|_{2+\delta}\le2\|Y_t(d,u_0)\|_{2+\delta}$. The covariance bound in Appendix~\ref{app:mixing} therefore gives absolute convergence of the covariance sums for $r_\gamma(X_t(u_0))$, $\Delta_t$ and $\nu_{d,t}$. For $d=0,1$, write $Y_t(d,u_0)-X_t(u_0)'\gamma=r_\gamma(X_t(u_0))+(2d-1)\Delta_t+\nu_{d,t}$. It follows that
\[
\begin{aligned}
 \operatorname{LRV}[Y_t(d,u_0)-X_t(u_0)'\gamma]
 ={}&\operatorname{LRV}[\nu_{d,t}]+\operatorname{LRV}[\Delta_t]
       +\operatorname{LRV}[r_\gamma(X_t(u_0))]\\
 &+2(2d-1)\operatorname{LRV}[r_\gamma(X_t(u_0)),\Delta_t].
\end{aligned}
\]
Reversing the lag in one cross-covariance sum gives the factor of two. Averaging over the two treatment states and applying \eqref{eq:time} proves \eqref{eq:function}. Keeping only lag zero yields the same three variance components as in \citet{Noack2026} for conventional RD.

To see why we estimate long-run variances separately on the two sides of the cutoff, write $\sigma_{\tau s}^2$ for the long-run variance of $Y_t(d_s,u_0)-X_t(u_0)'\gamma$. Orthogonality of the disturbances to $X_t(u_0)$ at every lag and the preceding decomposition give
\[
 \begin{aligned}
 \Omega_{XY,+}-\Omega_{XY,-}&=2\operatorname{LRV}[X_t(u_0),\Delta_t],\\
 \sigma_{\tau+}^2-\sigma_{\tau-}^2
 &=\Omega_{YY,+}-\Omega_{YY,-}-2\gamma'(\Omega_{XY,+}-\Omega_{XY,-})\\
 &=4\operatorname{LRV}[r_\gamma(X_t(u_0)),\Delta_t]
 +\operatorname{LRV}[\nu_{1,t}]-\operatorname{LRV}[\nu_{0,t}].
 \end{aligned}
\]
If the treatment effect is constant almost surely, the adjusted outcomes differ by a constant and their long-run variances agree for every $\gamma$. A constant conditional mean effect makes the two cross-covariances equal but allows the disturbance long-run variances to differ.

The two adjusted outcomes can have equal long-run variances even when the cross-covariances differ. For $m(d,u_0,x)=a_d+\beta_d'x$, the population coefficient for pooled WLS is $(\beta_0+\beta_1)/2$, so $r_{\gamma_0}$ is constant. If the disturbances have equal long-run variances, so do the adjusted outcomes at $\gamma_0$, even if $\Omega_{XY,+}-\Omega_{XY,-}=\Omega_{XX}(\beta_1-\beta_0)\ne0$.

\subsection{Proof of Proposition~\ref{prop:optimal}}\label{app:optimal}
Differentiating $V_\tau(\gamma)$ in \eqref{eq:time} with respect to $\gamma$ gives the first-order condition
\[
 \Omega_{XX}\gamma^*=\bar\Omega_{XY}.
\]
Positive definiteness of $\Omega_{XX}$ makes the objective strictly convex, so the solution is unique. Substitution in \eqref{eq:time} gives \eqref{eq:opt}. Expanding around $\gamma^*$ gives
\[
 \frac{V_\tau(\gamma)-V_\tau(\gamma^*)}{\mathcal V_K} = (\gamma-\gamma^*) '\Omega_{XX}(\gamma-\gamma^*) +2(\gamma-\gamma^*) '(\Omega_{XX}\gamma^*-\bar\Omega_{XY}) = (\gamma-\gamma^*) '\Omega_{XX}(\gamma-\gamma^*) ,
\]
where the linear term vanishes by the first-order condition.

\subsection{Probability limit of the pooled WLS coefficient}\label{app:pooled}
Maintain Assumptions~\ref{Assumption_continuity}--\ref{Assumption_bandwdith} and suppose $\operatorname{Var}[X_t(u_0)]$ is positive definite. For an array $F=(F_{t,T})$, write $\langle F\rangle=T^{-1}\sum_t K_h(u_t-u_0)F_{t,T}$. In the sample moments of $X_{t,T},Y_{t,T},X_{t,T}X_{t,T}'$ and $X_{t,T}Y_{t,T}$, replace the variables by their associated values at $u_0$ for the observed treatment state $D_t$. The uniform $L^2$ approximation in Appendix~\ref{app:general} and the bounded total weight make the error $o_p(1)$. For products use Cauchy--Schwarz on each term of $AB-xy=(A-x)B+x(B-y)$. The same argument applies after multiplying by $z_t$, which is bounded in the window.

On each side the stationary variables and their products are integrable by the moment bounds and ergodic by mixing. Their local weighted averages converge in probability to their expectations times the corresponding kernel integrals. To see this, first take step weights. On each interval the ergodic theorem gives almost sure convergence for averages starting at a fixed index. By stationarity, an average of the same length starting at a $T$-dependent index has the same distribution and thus converges in probability. For piecewise Lipschitz weights, step approximation makes the expected absolute error arbitrarily small, with finitely many endpoints contributing $O\bigl((Th)^{-1}\bigr)$.

It follows that on each side the fitted intercepts for $Y$ and $X$ converge in probability to $m_{d_s}(u_0)$ and $g(u_0)$, respectively, and the fitted slopes on $z_t$ converge in probability to zero. Indeed, the limiting normal equations are those for fitting a constant mean with an intercept and slope, and the limiting moment matrix is nonsingular by Appendix~\ref{app:weights}.

On each side, the weighted residuals of each regression sum to zero and have zero inner product with $z_t$. Hence, when the pooled design has full rank, the normal equation for its covariate coefficient is $\widehat Q\hat\gamma_0=\widehat C$, where
\[
 \widehat Q=\langle XX'\rangle-\langle\hat X\hat X'\rangle,
 \qquad
 \widehat C=\langle XY\rangle-\langle\hat X\hat Y\rangle .
\]
The separate intercepts absorb $m_0(u_0)$ and $m_1(u_0)$ for $Y$ and the common $g(u_0)$ for $X$, so products of these means cancel in both differences. Each side has limiting kernel mass $\mu_0^+$ by Assumption~\ref{Assumption_kernel}. Consequently,
\[
 \widehat Q\xrightarrow{p}2\mu_0^+\operatorname{Var}[X_t(u_0)],\qquad
 \widehat C\xrightarrow{p}2\mu_0^+\tfrac12\bigl\{\operatorname{Cov}[X_t(u_0),Y_t(0,u_0)]
 +\operatorname{Cov}[X_t(u_0),Y_t(1,u_0)]\bigr\}.
\]
Since both local designs have full rank for large $T$ and $\operatorname{Var}[X_t(u_0)]$ is positive definite, the pooled design has full rank with probability tending to one. On this event $\hat\gamma_0=\widehat Q^{-1}\widehat C$, which proves \eqref{gamma}. The gradient of the average single-period variance of the two adjusted outcomes is
\[
 2\Bigl(\operatorname{Var}[X_t(u_0)]\gamma
 -\tfrac12\bigl\{\operatorname{Cov}[X_t(u_0),Y_t(0,u_0)]
 +\operatorname{Cov}[X_t(u_0),Y_t(1,u_0)]\bigr\}\Bigr),
\]
so the population coefficient $\gamma_0$ is its unique minimizer.

\subsection{Efficiency gains and approximation error}\label{app:cases}
The two examples isolate the terms in \eqref{eq:approxvar}. In each case the conditional mean effect is constant, so $\operatorname{LRV}[\Delta_t]=0$. Take the processes to be constant in $u$ throughout $\mathcal U$. Let the $\zeta_t$ be independent, each taking the values $-1$ and $1$ with equal probability. Let the bounded i.i.d.\ mean-zero shocks $\varepsilon_t$ be independent of the entire sequence $\{\zeta_t\}$.

\paragraph{A better single-period fit and a less precise jump estimate.}\label{app:wls-case}
Set
\[
 X_t(u_0)=\zeta_t+2\zeta_{t-1},\qquad
 Y_t(d,u_0)=d\tau+\tfrac32\zeta_t-\zeta_{t-1}+\varepsilon_t.
\]
Each value of $X_t(u_0)$ identifies the pair $(\zeta_t,\zeta_{t-1})$. Thus the centered approximation error is $(3/2-\gamma)\zeta_t-(1+2\gamma)\zeta_{t-1}$, with
\[
 \begin{aligned}
 \operatorname{Var}[r_\gamma(X_t(u_0))]&=(3/2-\gamma)^2+(1+2\gamma)^2,\\
 \operatorname{LRV}[r_\gamma(X_t(u_0))]&=(1/2-3\gamma)^2.
 \end{aligned}
\]
Minimizing these expressions as in \eqref{eq:criteria} gives $\gamma_0=-1/10$ and $\gamma^*=1/6$. Relative to no adjustment, using $\gamma_0$ lowers the single-period variance of the approximation error from $3.25$ to $3.20$ but changes the lag-one covariance from $-1.50$ to $-1.28$. The negative covariance offsets less of the single-period variance. By \eqref{eq:function}, the resulting increase in the asymptotic variance of the jump estimator satisfies
\[
 \frac{V_\tau(\gamma_0)-V_\tau(0)}{\mathcal V_K}
 =(3.20-3.25)+2(-1.28+1.50)=0.39 .
\]
At $\gamma^*$ the centered approximation error is $\tfrac43(\zeta_t-\zeta_{t-1})$. Its covariances at lags $-1$ and $1$ exactly offset its positive variance. The long-run variance of the approximation error falls from $0.64$ at $\gamma_0$ to zero at $\gamma^*$. Thus the efficiency loss of pooled WLS relative to the optimal linear adjustment is $0.64\mathcal V_K$.

\paragraph{Approximation error under the optimal linear adjustment.}\label{app:ma}
For $0<\phi<1$ and $\theta\ne0$, set
\[
 X_t(u_0)=\zeta_t+\phi\zeta_{t-1},\qquad
 Y_t(d,u_0)=\beta X_t(u_0)+\theta X_t(u_0)^2+(d-1/2)\tau+\varepsilon_t .
\]
Here $a_*(x)=\beta x+\theta x^2$. Since $X_t(u_0)^2-\mathbb E[X_t(u_0)^2]=2\phi\zeta_t\zeta_{t-1}$ is uncorrelated with $X_{t+k}(u_0)$ at every lag, both projection equations give $\gamma_0=\gamma^*=\beta$. Pooled WLS therefore incurs no efficiency loss. The centered approximation error $2\theta\phi\zeta_t\zeta_{t-1}$ is serially uncorrelated, so the second term in \eqref{eq:approxvar} is $4\theta^2\phi^2>0$.

\section{Long-Run Covariance Estimation}\label{proof}
\subsection{Lag kernel conditions}\label{app:kernel}
Let $\kappa$ be a bounded, symmetric lag kernel with $\kappa(0)=1$. We require $\sum_{j\in\mathbb Z}|\kappa(j/L)|\le C_\kappa L$ for $L\ge1$. We also require positive semidefiniteness, meaning that for all $L$ and all finite real sequences $(a_t)$,
\[
 \sum_{t,i}\kappa\bigl((t-i)/L\bigr)a_ta_i\ge0 .
\]

To state the oracle consistency condition, let $x=(x_t)_{t\in I}$ be a real sequence on an interval $I$ of $n$ consecutive observations and write
\[
 Q_L(x)=\frac1n\sum_{t,i\in I} \kappa\Bigl(\frac{t-i}{L}\Bigr)x_tx_i.
\]
On each side $s$, we require $Q_L(R)\xrightarrow{p}\operatorname{LRV}[R]$ as $n\to\infty$, $L\to\infty$ and $L/n\to0$ for every fixed linear combination $R_t$ of the centered stationary vector $\bigl(Y_t(d_s,u_0)-m_{d_s}(u_0),X_t(u_0)'-g(u_0)'\bigr)'$. For a data-driven lag span $\hat L$ \citep{Andrews1991,Newey1994}, the consistency argument would require uniform control over the possible choices of $\hat L$, even if $\hat L/L\xrightarrow{p}1$.

\subsection{Proof of Proposition~\ref{prop:hac}}\label{app:hacproof}
Fix side $s$ and take $I=I_s$ and $n=\lfloor Th\rfloor$ in the definition of $Q_L$ above. By the polarization identity at the end of this proof, it suffices to show $Q_L(\hat R)\xrightarrow{p}\operatorname{LRV}[R]$ for every fixed linear combination. Apply this linear combination to the centered stationary vector at $u_0$, to $H_t(D_t,u_t)-\mathbb{E}[H_t(D_t,u_t)]$ and to the local linear regression residuals to obtain $R_t$, $\tilde R_t$ and $\hat R_t$, respectively. For any two real sequences $x$ and $y$, positive semidefiniteness gives $Q_L(x)\ge0$ and, by Cauchy--Schwarz for the associated bilinear form,
\begin{equation}\label{eq:cs}
 \bigl|Q_L(x+y)-Q_L(x)-Q_L(y)\bigr|\le 2\sqrt{Q_L(x)Q_L(y)} .
\end{equation}

For fixed $d$, stationarity implies that $(R_t)_{t\in I_s}$ has the same distribution as the first $n$ observations of the process at $u_0$. Oracle consistency therefore gives $Q_L(R)\xrightarrow{p}\operatorname{LRV}[R]$. On $I_s$, $\chi_t=\tilde R_t-R_t$ is the same linear combination of the centered differences in \eqref{freeze}. The bound on the lag kernel $\kappa$ is independent of $L$, so
\[
 0\le\mathbb{E}\bigl[Q_L(\chi)\bigr]\le C\sum_{|j|<n}\sup_{t,t+j\in I_s}\bigl|\operatorname{Cov}[\chi_t,\chi_{t+j}]\bigr|\longrightarrow0,
\]
by dominated convergence. Indeed, the uniform $L^2$ approximation makes each fixed-lag supremum tend to zero, while the summable bound $4c(j)$ makes the tail uniformly small in $n$ and $L$. By Markov's inequality $Q_L(\chi)=o_p(1)$, and \eqref{eq:cs} gives $Q_L(\tilde R)\xrightarrow{p}\operatorname{LRV}[R]$.

It remains to replace the true means in $\tilde R_t$ by the fitted values used in $\hat R_t$. On each side the first-order Taylor expansion of the mean in $z_t$ has uniform error $O(h^2)$, so the remainder contributes $O(h^2)$ to the fitted intercept and slope. Each coefficient is a weighted sum with weights bounded by $C/(Th)$ on $O(Th)$ observations, by the design argument in Appendix~\ref{app:weights}. The summable covariance bound gives variance $O((Th)^{-1})$ for each centered sum. Since $|z_t|\le1$ on $I_s$, $\sup_{t\in I_s}|\hat R_t-\tilde R_t|=O_p\bigl(h^2+(Th)^{-1/2}\bigr)$. Applying $2|xy|\le x^2+y^2$ to $x=\hat R_t-\tilde R_t$ and $y=\hat R_i-\tilde R_i$ and using $\sum_j|\kappa(j/L)|\le C_\kappa L$,
\[
 Q_L(\hat R-\tilde R)\le\frac{C_\kappa L}{n}\sum_{t\in I_s}(\hat R_t-\tilde R_t)^2
 =O_p\Bigl(Lh^4+\frac{L}{Th}\Bigr)=o_p(1)
\]
by \eqref{eq:rates}. With $e=\hat R-\tilde R$, the cross term in \eqref{eq:cs} is bounded in absolute value by
\[
 2\sqrt{Q_L(\tilde R)Q_L(e)}
 =O_p\bigl(\sqrt L\,h^2+\sqrt{L/(Th)}\bigr)=o_p(1).
\]
Thus $Q_L(\hat R)-Q_L(\tilde R)=o_p(1)$ and $Q_L(\hat R)\xrightarrow{p}\operatorname{LRV}[R]$.

By \eqref{eq:hac}, every quadratic form of $\widehat\Omega_s$ equals $Q_L(\hat R)$ for the corresponding linear combination and is therefore nonnegative. Applying the polarization identity to each pair of coordinates recovers the off-diagonal entries from the quadratic forms for the two coordinates and their sum, both in the sample and in the limit. Since $p$ is fixed, $\widehat\Omega_s\xrightarrow{p}\Omega_s$ on each side. Averaging the blocks gives \eqref{eq:lrvcons}.

\subsection{Verification for the Bartlett kernel}
The Bartlett kernel $\kappa(x)=(1-|x|)_+$ is bounded and symmetric with $\kappa(0)=1$ and satisfies $\sum_{j\in\mathbb Z}|\kappa(j/L)|=L$ for every positive integer $L$. To express $Q_L(R)$ as a sum of squares, include all starting points $j$ for which the $L$ consecutive observations overlap $I_s$, and in each sum include only observations in $I_s$. Then
\begin{equation}\label{eq:movingsums}
 Q_L(R)=\frac{1}{n}\sum_{t,i\in I_s}\bigl(1-|t-i|/L\bigr)_+R_t R_i
 =\frac{1}{n}\sum_j
       \left(\frac1{\sqrt L}\sum_{\substack{j\le t<j+L\\t\in I_s}}R_t\right)^2 ,
\end{equation}
since each pair $(t,i)$ occurs in exactly $\bigl(L-|t-i|\bigr)_+$ moving sums. This identity holds for any finite real sequence on any interval, so the Bartlett kernel is positive semidefinite.

When all $L$ terms lie in $I_s$, let $S_{j,L}=L^{-1/2}\sum_{t=j}^{j+L-1}R_t$. By stationarity,
\[
 \mathbb{E}[S_{j,L}^2]=\sum_{|k|<L}\bigl(1-|k|/L\bigr)\operatorname{Cov}[R_t,\,R_{t+k}]\longrightarrow\operatorname{LRV}[R].
\]
If $\operatorname{LRV}[R]>0$, the joint mixing bound from Lemma~\ref{lem:mixing} and the moments in Assumption~\ref{Assumption_mixing} allow us to apply the central limit theorem of \citet[Theorem~1.7]{Ibragimov1962} to obtain $S_{j,L}\xrightarrow{d}N\bigl(0,\,\operatorname{LRV}[R]\bigr)$. If $\operatorname{LRV}[R]=0$, $\mathbb{E}[S_{j,L}^2]\to0$ implies $S_{j,L}\xrightarrow{p}0$. In both cases, convergence in distribution and convergence of the second moments imply uniform integrability of $S_{j,L}^2$.

Fix $M>0$ and truncate each squared sum at $M$. For sums starting $k$ periods apart, the absolute covariance of the truncated terms is bounded by $CM^2$ when $0\le k<L$ and by $CM^2\alpha(k-L+1)$ when $k\ge L$. Since $\sum_{k\ge1}\alpha(k)<\infty$ and $L/n\to0$,
\[
 \operatorname{Var}\left[\frac{1}{n}\sum_{j,j+L-1\in I_s}\min\bigl(S_{j,L}^2,\,M\bigr)\right]
 \le \frac{CM^2}{n}\left(L+\sum_{k\ge1}\alpha(k)\right)\to0.
\]
For fixed $M$, the truncated average differs from its expectation by $o_p(1)$. As $M\to\infty$, uniform integrability makes the expected truncation error arbitrarily small uniformly in $L$. There are $n-L+1$ sums entirely within $I_s$. Since $(L-1)/n\to0$ and $\mathbb{E}[S_{j,L}^2]\to\operatorname{LRV}[R]$, their contribution converges in probability to $\operatorname{LRV}[R]$. Absolute summability uniformly bounds the second moment of each normalized boundary sum, so the $2(L-1)$ sums that extend beyond $I_s$ contribute $O_p(L/n)$. Hence $Q_L(R)\xrightarrow{p}\operatorname{LRV}[R]$ without a fourth-moment assumption.

\section{Bandwidth Choice and Robust Bias Correction}\label{sec:rbc}
\subsection{Inference at the AMSE bandwidth}
For a fixed $\gamma$, the leading squared bias and variance give the asymptotic mean squared error (AMSE) criterion $h^4\beta_\tau^2+V_\tau(\gamma)/(Th)$. For $\hat\gamma\xrightarrow{p}\gamma$, we evaluate this criterion at the limiting coefficient $\gamma$. If $\beta_\tau\ne0$ and $V_\tau(\gamma)>0$, the minimizing bandwidth is
\begin{equation}\label{eq:hamse}
 h_{\mathrm{AMSE}}=\left(\frac{V_\tau(\gamma)}{4T \beta_\tau^2}\right)^{1/5}.
\end{equation}

A smaller $V_\tau(\gamma)$ reduces both the optimal bandwidth and the absolute leading bias at that bandwidth. To measure the bias relative to the standard error, maintain Assumptions~\ref{Assumption_continuity}--\ref{Assumption_bandwdith} and suppose $\hat\gamma\xrightarrow{p}\gamma$ and \eqref{eq:lrvcons} holds. With $h=c\,h_{\mathrm{AMSE}}$ for a fixed $c>0$, we have $Th^7\to0$. Substituting \eqref{eq:hamse} into \eqref{bias} gives
\[
 \frac{\sqrt{Th}\,B_Y}{\sqrt{V_\tau(\gamma)}}
 =\frac{\sqrt{Th^5}\,\beta_\tau}{\sqrt{V_\tau(\gamma)}}
 =\tfrac12 c^{5/2}\operatorname{sgn}(\beta_\tau).
\]
By Theorem~\ref{thm:general}(iii) and Slutsky's theorem, the uncorrected statistic therefore satisfies
\[
 \frac{\hat\tau(\hat\gamma)-\tau}
      {\widehat{\mathrm{se}}\bigl(\hat\tau(\hat\gamma)\bigr)}
 \xrightarrow{d}
 N\!\left(\tfrac12 c^{5/2}\operatorname{sgn}(\beta_\tau),\,1\right).
\]
At $c=1$ the absolute leading bias is half a standard error to first order, regardless of the adjustment. Multiplying the bandwidth by a fixed factor in $(0,1)$ shrinks the shift but leaves it nonzero. For a given interval length, the normal probability is highest when the interval is centered at the mean. The usual symmetric interval therefore has limiting coverage below $1-\alpha$.

\subsection{Robust bias correction and equivalent weights}\label{app:bc}
To retain the bandwidth $h$ chosen for point estimation, we can estimate and subtract the leading bias. Robust bias correction \citep{Calonico2014,Calonico2018} accounts for the sampling variability of this estimate and its covariance with the local linear jump estimator. We use bandwidth $h$ for the local linear fit and a pilot bandwidth $b$ for the local quadratic fit, each common to the two sides. Both fits use the same kernel $K$ and adjustment $\gamma$.

On side $s$, regress $Y_{t,T}-X_{t,T}'\gamma$ on $1,z_{t,b},z_{t,b}^2$ with weights $K_b(u_t-u_0)$, where $z_{t,b}=(u_t-u_0)/b$. Let $\hat\beta_{2,s}(\gamma)$ be the coefficient on $z_{t,b}^2$ and $c_{t,T}(b)$ the weight of observation $t$ in this coefficient. The signed second moment of the local linear weights on side $s$ is $M_{s,T}=\sum_{t\text{ on side }s}\ell_{t,T}z_t^2$. Since $z_{t,b}=(h/b)z_t$, the bias estimate and the bias-corrected jump estimator are
\[
 \begin{aligned}
 \widehat B(\gamma)&=\left(\frac hb\right)^2
 \bigl[M_{-,T}\hat\beta_{2,-}(\gamma)+M_{+,T}\hat\beta_{2,+}(\gamma)\bigr],\\
 \hat\tau^{\mathrm{bc}}(\gamma)&=\hat\tau(\gamma)-\widehat B(\gamma).
 \end{aligned}
\]

\begin{proposition}\label{prop:rbc}
Suppose both fits have full rank on each side. For $t$ on side $s$, define the bias-corrected weight
\[
 \ell^{\mathrm{bc}}_{t,T}
 =\ell_{t,T}-\left(\frac hb\right)^2 M_{s,T}c_{t,T}(b).
\]
For every $\gamma$,
\[
 \hat\tau^{\mathrm{bc}}(\gamma)
 =\sum_t\ell^{\mathrm{bc}}_{t,T}\bigl(Y_{t,T}-X_{t,T}'\gamma\bigr).
\]
These weights reproduce the jump of any pair of quadratic polynomials, one on each side. When $b=h$, $\hat\tau^{\mathrm{bc}}(\gamma)$ equals the difference between the two local quadratic intercepts.
\end{proposition}

\begin{proof}
Substituting the weighted sum for $\hat\beta_{2,s}(\gamma)$ gives the stated weights. On each side the pilot extracts the coefficient of $z_{t,b}^2$ exactly from any quadratic polynomial. Since $z_t=(b/h)z_{t,b}$, this gives
\[
 \sum_{t\text{ on side }s} c_{t,T}(b)(1,z_t,z_t^2)
 =\bigl(0,0,(b/h)^2\bigr).
\]
Thus the correction preserves the signed intercept and first moment of the local linear weights and subtracts exactly $M_{s,T}$ from their second moment. When $b=h$, the bias-corrected weights on each side also have the form $K(z_t)$ times a polynomial of degree at most two. Full rank makes the weights of this form with moments $(\pm1,0,0)$ unique, so they are the signed local quadratic intercept weights.
\end{proof}

\subsection{Pilot weights and bias estimation}\label{app:quad}
Take $b\to0$ and $Tb\to\infty$. Use $|z_{t,b}|$ as the running variable on each side in the pilot regression. Reflecting the left side changes the sign of the linear coefficient and leaves the quadratic coefficient unchanged. For $x\ge0$, write
\[
 \begin{aligned}
 v_2(x)&=(1,x,x^2)',\qquad V_2=\int_0^\infty v_2(x)v_2(x)'K(x)\,dx,\\
 \psi_{\mathrm{curv}}(x)&=(0,0,1)V_2^{-1}v_2(x)K(x).
 \end{aligned}
\]
The polynomial argument in Appendix~\ref{app:weights} gives $V_2\succ0$. On each side the sample moment matrix with weights $K(z_{t,b})/(Tb)$ differs from $V_2$ by $O((Tb)^{-1})$. Hence both pilot designs have full rank for all sufficiently large $T$, and uniformly over the pilot window,
\[
 Tb\,c_{t,T}(b)=\psi_{\mathrm{curv}}(|z_{t,b}|)+O((Tb)^{-1}).
\]
The weights vanish outside that window. In particular, $\sum_t|c_{t,T}(b)|=O(1)$ and $\sum_t c_{t,T}(b)^2=O((Tb)^{-1})$.

For fixed $\gamma$, polynomial reproduction and the Taylor remainder in Assumption~\ref{Assumption_smooth} give a deterministic error of order $O(b^3)$ in the quadratic coefficient. The weight bounds above and the summable covariance bound from Appendix~\ref{app:mixing} give variance $O((Tb)^{-1})$. Thus, on side $s$ with $d=d_s$,
\[
 \hat\beta_{2,s}(\gamma)
 =\tfrac{b^2}{2}\bigl[m_d''(u_0)-g''(u_0)'\gamma\bigr]
  +O_p\bigl(b^3+(Tb)^{-1/2}\bigr).
\]
Substituting $M_{s,T}=\pm\mathcal B_K+O((Th)^{-1})$ cancels the leading covariate curvature terms and yields
\[
 \widehat B(\gamma)-B_Y
 =O_p\!\left(h^2b+\frac hT+\frac{(h/b)^2}{\sqrt{Tb}}\right).
\]
On the $\sqrt{Th}$ scale the stochastic term is $O_p((h/b)^{5/2})$ and can contribute at first order for comparable bandwidths. The sum of the squared bias-corrected weights accounts for this variation and for the covariance between the two fits.

\pagebreak[0]
\begin{samepage}
\subsection{Limiting distribution of the bias-corrected jump estimator}
\begin{theorem}\label{thm:rbc}
Suppose Assumptions~\ref{Assumption_continuity}--\ref{Assumption_bandwdith} hold and $\hat\gamma\xrightarrow{p}\gamma$. Let $b$ be deterministic with
\[
 b\to0,\qquad h/b=O(1),\qquad Th^5b^2\to0.
\]
Then $\sum_t(\ell^{\mathrm{bc}}_{t,T})^2\asymp(Th)^{-1}$ and
\[
 \frac{\hat\tau^{\mathrm{bc}}(\hat\gamma)-\tau}
      {\sqrt{\sum_t(\ell^{\mathrm{bc}}_{t,T})^2}}
 \xrightarrow{d}N\!\left(0,\frac{V_\tau(\gamma)}{\mathcal V_K}\right).
\]
\end{theorem}
\end{samepage}

\pagebreak[0]
\begin{proof}
Since $Th\to\infty$ and $h/b=O(1)$, we have $Tb\to\infty$.
By Proposition~\ref{prop:rbc}, the bias-corrected weights reproduce the constant, linear and quadratic terms on each side. For $f_s$ as in \eqref{meanexp}, the Taylor remainder in the local linear fit is $O(h^3)$. In the pilot it is $O(b^3)$, multiplied by $(h/b)^2 M_{s,T}$ with $M_{s,T}=\pm\mathcal B_K+O((Th)^{-1})$. Thus
\[
 \sum_{t\text{ on side }s}\ell^{\mathrm{bc}}_{t,T}f_s(u_t)
 =\pm f_s(u_0)+O(h^3+h^2b).
\]
The sign is positive on the right and negative on the left. Since $Th^5b^2\to0$ and $Th^7=(h/b)^2Th^5b^2\to0$, the remainder is negligible on the $\sqrt{Th}$ scale.

Since $h/b$ is bounded, every subsequence has a further subsequence along which $h/b\to \rho_{\mathrm{bc}}$ for some $\rho_{\mathrm{bc}}\ge0$. Work along this further subsequence. First take $\rho_{\mathrm{bc}}>0$. In the $z_t$ coordinate the two windows lie in a fixed compact interval. For $z>0$ define
\[
 \psi^{\mathrm{bc}}_{\rho_{\mathrm{bc}}}(z)=\psi(z)-\rho_{\mathrm{bc}}^3\mathcal B_K\psi_{\mathrm{curv}}(\rho_{\mathrm{bc}} z),
 \qquad \psi^{\mathrm{bc}}_{\rho_{\mathrm{bc}}}(-z)=-\psi^{\mathrm{bc}}_{\rho_{\mathrm{bc}}}(z).
\]
Use the right-side formula at zero. Two powers of $h/b$ come from rescaling the quadratic term and the third from the ratio of the weight normalizations. The weight approximations in Appendices~\ref{app:weights} and~\ref{app:quad} give
\[
 \frac1{Th}\sum_t
 \bigl[Th\ell^{\mathrm{bc}}_{t,T}-\psi^{\mathrm{bc}}_{\rho_{\mathrm{bc}}}(z_t)\bigr]^2\to0 .
\]
Indeed, away from arbitrarily small neighborhoods of the finitely many kernel discontinuities and their rescaled locations, the convergence is uniform by piecewise Lipschitz continuity. The weights after scaling are uniformly bounded on the remaining neighborhoods.

When $\rho_{\mathrm{bc}}=0$, the pilot window may be wider in the $z_t$ coordinate, but
\[
 Th\sum_t(\ell^{\mathrm{bc}}_{t,T}-\ell_{t,T})^2
 =O\bigl((h/b)^5\bigr)=o(1).
\]
Thus the same approximation holds with $\psi^{\mathrm{bc}}_0=\psi$. In both cases,
\[
 Th\sum_t(\ell^{\mathrm{bc}}_{t,T})^2
 \longrightarrow\int_{\mathbb R}\psi^{\mathrm{bc}}_{\rho_{\mathrm{bc}}}(z)^2\,dz\in(0,\infty).
\]
The integral is positive because $\int_0^\infty\psi(z)\,dz=1$ and $\int_0^\infty\psi_{\mathrm{curv}}(x)\,dx=0$ by reproduction of constants. Each side contributes half by symmetry. Since every subsequence admits such a limit along a further subsequence, the asserted order of the sum of squares follows.

For centered observations, the summable covariance bound in Appendix~\ref{app:mixing} makes the mean-square error of replacing the scaled weights by $\psi^{\mathrm{bc}}_{\rho_{\mathrm{bc}}}(z_t)$ negligible in the normalized sum. This bound applies over both windows since $h,b\to0$. We can now apply \eqref{freeze} and the same step-function argument to the bounded, compactly supported, piecewise Lipschitz function $\psi^{\mathrm{bc}}_{\rho_{\mathrm{bc}}}$. For fixed $\gamma$ the limiting variance on the $\sqrt{Th}$ scale is
\[
 \frac{V_\tau(\gamma)}{\mathcal V_K}
 \int_{\mathbb R}\psi^{\mathrm{bc}}_{\rho_{\mathrm{bc}}}(z)^2\,dz .
\]
For the covariates, the two constant terms cancel, and the same remainder and variance bounds give $\sqrt{Th}\sum_t\ell^{\mathrm{bc}}_{t,T}X_{t,T}=O_p(1)$. Its inner product with $\hat\gamma-\gamma$ is $o_p(1)$. Dividing the scaled jump error by $\sqrt{Th\sum_t(\ell^{\mathrm{bc}}_{t,T})^2}$ gives the limit in Theorem~\ref{thm:rbc} for every $\rho_{\mathrm{bc}}$, and hence for the full sequence.
\end{proof}

For given $h$ and $b$, the bias-corrected weights do not depend on $\gamma$. Hence $\gamma^*$ also minimizes the asymptotic variance of $\hat\tau^{\mathrm{bc}}(\gamma)$ when $\Omega_{XX}$ is positive definite. For $V_\tau(\gamma)>0$, \eqref{eq:lrvcons} and Slutsky's theorem give the robust bias-corrected confidence interval in Section~\ref{sec:ci}, including at $h=h_{\mathrm{AMSE}}$ when $\beta_\tau\ne0$. This first-order result does not compare coverage error rates as in \citet{Calonico2018} for conventional RD.


\begin{thebibliography}{}

\bibitem[Anderson(2014)]{Anderson2014}
Anderson, M.~L. (2014).
Subways, strikes, and slowdowns: The impacts of public transit on traffic congestion.
\emph{American Economic Review} 104(9), 2763--2796.

\bibitem[Andrews(1991)]{Andrews1991}
Andrews, D.~W.~K. (1991).
Heteroskedasticity and autocorrelation consistent covariance matrix estimation.
\emph{Econometrica} 59(3), 817--858.

\bibitem[Auffhammer and Kellogg(2011)]{Auffhammer2011}
Auffhammer, M. and R.~Kellogg (2011).
Clearing the air? {T}he effects of gasoline content regulation on air quality.
\emph{American Economic Review} 101(6), 2687--2722.

\bibitem[Bojinov and Shephard(2019)]{Bojinov2019}
Bojinov, I. and N.~Shephard (2019).
Time series experiments and causal estimands: Exact randomization tests and trading.
\emph{Journal of the American Statistical Association} 114(528), 1665--1682.

\bibitem[Calonico et~al.(2018)Calonico, Cattaneo, and Farrell]{Calonico2018}
Calonico, S., M.~D. Cattaneo, and M.~H. Farrell (2018).
On the effect of bias estimation on coverage accuracy in nonparametric inference.
\emph{Journal of the American Statistical Association} 113(522), 767--779.

\bibitem[Calonico et~al.(2019)Calonico, Cattaneo, Farrell, and Titiunik]{Calonico2019}
Calonico, S., M.~D. Cattaneo, M.~H. Farrell, and R.~Titiunik (2019).
Regression discontinuity designs using covariates.
\emph{The Review of Economics and Statistics} 101(3), 442--451.

\bibitem[Calonico et~al.(2014)Calonico, Cattaneo, and Titiunik]{Calonico2014}
Calonico, S., M.~D. Cattaneo, and R.~Titiunik (2014).
Robust nonparametric confidence intervals for regression-discontinuity designs.
\emph{Econometrica} 82(6), 2295--2326.

\bibitem[Callaway and Sant'Anna(2021)]{CallawaySantAnna2021}
Callaway, B. and P.~H.~C. Sant'Anna (2021).
Difference-in-differences with multiple time periods.
\emph{Journal of Econometrics} 225(2), 200--230.

\bibitem[Dahlhaus(1997)]{Dahlhaus1997}
Dahlhaus, R. (1997).
Fitting time series models to nonstationary processes.
\emph{The Annals of Statistics} 25(1), 1--37.

\bibitem[Davis(2008)]{Davis2008}
Davis, L.~W. (2008).
The effect of driving restrictions on air quality in {M}exico {C}ity.
\emph{Journal of Political Economy} 116(1), 38--81.

\bibitem[Hausman and Rapson(2018)]{Hausman2018}
Hausman, C. and D.~S. Rapson (2018).
Regression discontinuity in time: Considerations for empirical applications.
\emph{Annual Review of Resource Economics} 10, 533--552.

\bibitem[Ibragimov(1962)]{Ibragimov1962}
Ibragimov, I.~A. (1962).
Some limit theorems for stationary processes.
\emph{Theory of Probability and Its Applications} 7(4), 349--382.

\bibitem[Imbens and Lemieux(2008)]{ImbensLemieux2008}
Imbens, G.~W. and T.~Lemieux (2008).
Regression discontinuity designs: A guide to practice.
\emph{Journal of Econometrics} 142(2), 615--635.

\bibitem[Krei{\ss} and Rothe(2023)]{Alexander2023}
Krei{\ss}, A. and C.~Rothe (2023).
Inference in regression discontinuity designs with high-dimensional covariates.
\emph{The Econometrics Journal} 26(2), 105--123.

\bibitem[Newey and West(1987)]{Newey1987}
Newey, W.~K. and K.~D. West (1987).
A simple, positive semi-definite, heteroskedasticity and autocorrelation consistent covariance matrix.
\emph{Econometrica} 55(3), 703--708.

\bibitem[Newey and West(1994)]{Newey1994}
Newey, W.~K. and K.~D. West (1994).
Automatic lag selection in covariance matrix estimation.
\emph{The Review of Economic Studies} 61(4), 631--653.

\bibitem[Noack et~al.(2026)Noack, Olma, and Rothe]{Noack2026}
Noack, C., T.~Olma, and C.~Rothe (2026).
Flexible covariate adjustments in regression discontinuity designs.
\emph{Journal of Econometrics} 257, 106298.

\bibitem[Vogt(2012)]{Vogt2012}
Vogt, M. (2012).
Nonparametric regression for locally stationary time series.
\emph{The Annals of Statistics} 40(5), 2601--2633.

\bibitem[Wu and Zhao(2007)]{Wu2007}
Wu, W.~B. and Z.~Zhao (2007).
Inference of trends in time series.
\emph{Journal of the Royal Statistical Society: Series B} 69(3), 391--410.

\end{thebibliography}
\end{document}